\documentclass[prb, onecolumn, longbibliography]{revtex4-2}
\usepackage{graphicx}
\usepackage{amsmath}
\usepackage{amssymb}
\usepackage{color}
\usepackage{appendix}
\usepackage{braket}
\usepackage{bbm}
\usepackage{subfigure}
\usepackage{mathrsfs}

\usepackage[colorlinks,urlcolor=blue,citecolor=blue,linkcolor=blue]{hyperref}
\usepackage{lipsum}
\usepackage{diagbox}
\usepackage{multirow}

\begin{document}
\title{A Biorthogonal Formalism for Non-Hermitian Green's Functions: Analytic Continuation and Impurity Perturbation}
\author{Yongxu Fu}
\email{yongxufu@zjnu.edu.cn}
\affiliation{Department of Physics, Zhejiang Normal University, Jinhua 321004, China}

\begin{abstract}
Non-Hermitian systems possess biorthogonal eigenstates and complex spectra, which require a reformulation of Green's functions beyond the conventional Hermitian framework. We develop a biorthogonal formalism of the Matsubara, retarded, and advanced Green's functions and derive their spectral representations. With the Hatano-Nelson (HN) model as a representative case, we focus on constructing an effective analytic continuation for a given non-Hermitian spectrum, thereby obtaining the retarded (advanced) Green's functions from the Matsubara Green's function. Furthermore, when a quadratic impurity term is introduced as a perturbation into a free system, translational symmetry is broken; consequently, the generalized retarded (advanced) Green's functions should be employed to calculate the local density of states (LDOS). We present a detailed derivation of the LDOS for the HN model with a single-site impurity in both the Hermitian limit and the non-Hermitian case. The biorthogonal generalization of the LDOS to non-Hermitian systems removes the correspondence, valid in the Hermitian case, between the LDOS and the spatial distribution of single-particle eigenstates.
\end{abstract}

\maketitle

\noindent\textbf{Keywords:} non-Hermitian systems; Green's functions; analytic continuation; local density of states; impurity perturbation; Hatano-Nelson model

\section{Introduction}
Green's functions, which encode quantities such as single-particle excitations, response functions, densities of states, and transport properties, are essential tools in condensed matter physics \cite{negele2018book, mahan2000book, Altland_Simons_2010, nagaosa2013book}. In the Hermitian framework, the finite-temperature Matsubara Green's function is the more general object; in the zero-temperature limit it reduces to the ground-state expectation form (the vacuum propagator commonly used in quantum field theory is the special case with the particle vacuum as the ground state) \cite{peskin1995, Weinberg_1995, fradkin2013book}, while the retarded and advanced Green's functions are obtained by analytic continuation of the complex frequency $i\omega_n\to\omega\pm i\delta$ $(\delta\rightarrow 0^{+})$. The corresponding spectral representations and perturbative expansions are well established. In recent years, however, the rapid development of non-Hermitian physics has shown that non-Hermitian Hamiltonians arise naturally in open quantum systems, which can, for example, give rise to effective non-Hermitian Hamiltonians with nonreciprocal hopping \cite{lee2016skin,
leykam2017edge,bergholtzrev2021,ashida2020,torres2018anomalous,shen2018,kunst2018,yao2018,gong2018,kawabataprx,yokomizo2019,lee2019an,slager2020,origin2020,zhang2020,zhang2022uni,amoeba2024,alg-skin2025}. Their eigenvalues can be complex, and their eigenstates satisfy a biorthogonality relation rather than the standard orthonormal normalization. This requires a careful reexamination of the definition, spectral representation, and analytic-continuation prescription of Green's functions, issues that have not yet been fully explored. Although a number of studies have addressed non-Hermitian Green's functions, most have proceeded directly from the resolvent form $1/(\omega-H)$ \cite{zhang2009green,borgnia2020topo,
airnstein2021bbc,airnstein2021exp,xue2021simple,li2022exactformulas,hu2023green,fu2023green,chen2024formal,huang2025universal}; comparatively few studies have systematically addressed this problem from the fundamental definition.

In this paper, we provide a general discussion and generalization of the derivation of retarded and advanced Green's functions from the Matsubara Green's function under biorthogonal and complex-spectrum conditions. We further study the case of broken translational symmetry, in which the Green's function is no longer diagonal in momentum space; through a non-Hermitian generalization of the spectral function, this yields the local density of states (LDOS) in real space, whose sum gives the density of states (DOS). Specifically, we perform a perturbative expansion for a Hamiltonian consisting of a free part and a quadratic impurity term, and then apply it to the prototypical non-Hermitian Hatano-Nelson (HN) model \cite{hatano1996,hatano1997,hatano1998} with a single-site impurity term. Using the Green's function in the case of broken translational symmetry, we derive the expression for the LDOS. In Hermitian systems, the LDOS directly encodes the spatial distribution of single-particle eigenstates. This correspondence does not survive the biorthogonal generalization to non-Hermitian systems, where the LDOS can no longer be interpreted as the spatial profile of an impurity-modified single-particle eigenstate.

The remainder of this paper is organized as follows. In Sec. II, after reviewing the Matsubara Green's function, the retarded (advanced) Green's function, and the corresponding analytic continuation in the conventional Hermitian case, we generalize them to the biorthogonal formulation and the complex-spectrum case of non-Hermitian systems. Here the analytic continuation becomes subtle. We then present the perturbative series for a system consisting of a free part and a quadratic impurity term. In Sec. III, the concepts of the spectral function, the DOS, and the LDOS are introduced in non-Hermitian systems. In Sec. IV, these concepts are combined with the Green's functions and applied to the HN model with a single-site impurity to derive the expression for the LDOS.

\section{Generic Formalism of Green's functions of non-Hermitian Hamiltonians}

\subsection{Review the nonzero temperature Green's functions in Hermitian many-particle systems}
Within the conventional Hermitian framework, Green's functions serve as a central tool that encodes essential information about many-body systems in condensed matter physics. The Matsubara Green's function of fermions (bosons) is defined as \cite{mahan2000book}
\begin{align}
    \label{eqmatsubara}
    \mathscr{G}(\boldsymbol{p},\tau-\tau')=-\braket{T_{\tau}\hat{c}_{\boldsymbol{p}}(\tau)\hat{c}^{\dagger}_{\boldsymbol{p}}(\tau')},
\end{align}
where $T_{\tau}$ denotes the time-order operator, and $\braket{\ldots}$ represents the thermodynamic expectation. The imaginary time fermion (boson) operator in Heisenberg picture is $\hat{c}_{p}(\tau)=e^{\tau \hat{H}}\hat{c}_{p}e^{-\tau \hat{H}}$. Here, for notational simplicity, we have absorbed $\hat{H}-\mu \hat{N}$ into $\hat{H}$ and denote the momentum by $p$ in one-dimensional (1D) systems. Let the formal many-body eigenstates of $\hat{H}$ as $\ket{m}$, i.e., $\hat{H}\ket{m}=E_{m}\ket{m}$. The spectral representation of $\mathscr{G}(p,\tau),\tau>0$ is 
\begin{align}
    \label{eqmatusrep}
    \mathscr{G}(p,\tau)=-\frac{\mathrm{Tr}\left[e^{-\beta \hat{H}}\hat{c}_{p}(\tau)c^{\dagger}_{p}(0)\right]}{\mathrm{Tr}\left[e^{-\beta \hat{H}}\right]}=-\frac{1}{\mathscr{Z}}\sum_{n,m}e^{-\beta E_{n}}e^{(E_{n}-E_{m})\tau}\left|\braket{n|\hat{c}_{p}|m}\right|^{2},
\end{align}
where $\mathscr{Z}=\mathrm{Tr}\left[e^{-\beta \hat{H}}\right]=\sum_{n}e^{-\beta E_{n}}$ is the partition function. The frequency Fourier transformation of fermions (bosons) corresponds to $i\omega_{n}=i\frac{(2n+1)\pi }{\beta}$ ($i\frac{2\pi n}{\beta}$) with the imaginary time domain $\tau\in[-\beta,\beta]$ \cite{mahan2000book}, that is,
\begin{align}
    \mathscr{G}(p,i\omega_{n})=-\frac{1}{\mathscr{Z}}\sum_{n,m}\left|\braket{n|\hat{c}_{p}|m}\right|^{2}e^{-\beta E_{n}}\int_{0}^{\beta}\mathrm{d}\tau e^{(E_{n}-E_{m})\tau}e^{i\omega_{n}\tau}
   =\frac{1}{\mathscr{Z}}\sum_{n,m}\left|\braket{n|\hat{c}_{p}|m}\right|^{2}\frac{e^{-\beta E_{n}}\pm e^{-\beta E_{m}}}{i\omega_{n}+E_{n}-E_{m}},
\end{align}
where $+$ ($-$) corresponds to fermions (bosons).

The physical retarded (advanced) Green's function is defined as 
\begin{align}
    G_{ret}(p,t-t')&=-i\Theta(t-t')\braket{[\hat{c}_{p}(t),c^{\dagger}_{p}(t')]_{\pm}},\label{eqdefret} \\
    G_{adv}(p,t-t')&=i\Theta(t'-t)\braket{[\hat{c}_{p}(t),c^{\dagger}_{p}(t')]_{\pm}},\label{eqdefadv}
\end{align}
where $\pm$ corresponds to fermions (bosons). The operator in Heisenberg picture is $\hat{c}_{p}(t)=e^{i\hat{H}t}\hat{c}_{p}e^{-i\hat{H}t}$. The spectral representation of $G_{ret}(p,t-t')$ is
\begin{align}
    G_{ret}(p,t-t')=-i\frac{1}{Z}\Theta(t-t')\sum_{n,m}e^{i(E_{n}-E_{m})(t-t')}\left|\braket{n|\hat{c}_{p}|m}\right|^{2}\left(e^{-\beta E_{n}}\pm e^{-\beta E_{m}} \right),
\end{align}
where $Z=\mathscr{Z}$ is the partition function. Performing the frequency Fourier transformation, we obtain
\begin{align}
    G_{ret}(p,\omega)&=-i\frac{1}{Z}\sum_{n,m}\left|\braket{n|\hat{c}_{p}|m}\right|^{2}\left(e^{-\beta E_{n}}\pm e^{-\beta E_{m}} \right)\int_{0}^{+\infty}\mathrm{d}t e^{i(\omega+i\delta) t}e^{i(E_{n}-E_{m})t}\nonumber\\
    &=\frac{1}{Z}\sum_{n,m}\left|\braket{n|\hat{c}_{p}|m}\right|^{2}\frac{e^{-\beta E_{n}}\pm e^{-\beta E_{m}} }{\omega+E_{n}-E_{m}+i\delta},\\
    G_{adv}(p,\omega)&=i\frac{1}{Z}\sum_{n,m}\left|\braket{n|\hat{c}_{p}|m}\right|^{2}\left(e^{-\beta E_{n}}\pm e^{-\beta E_{m}} \right)\int_{0}^{+\infty}\mathrm{d}t e^{-i(\omega-i\delta) t}e^{-i(E_{n}-E_{m})t}\nonumber\\
    &=\frac{1}{Z}\sum_{n,m}\left|\braket{n|\hat{c}_{p}|m}\right|^{2}\frac{e^{-\beta E_{n}}\pm e^{-\beta E_{m}} }{\omega+E_{n}-E_{m}-i\delta},
\end{align}
where $\delta\rightarrow 0^{+}$ makes the integral convergence.
We can obtain the retarded (advanced) Green's function $G_{ret}(p,\omega)$ [$G_{adv}(p,\omega)$] by analytic continuation $i\omega_{n}\rightarrow \omega \pm i\delta$ with respect to the Matsubara Green's function $\mathscr{G}(p,i\omega_{n})$.

Consider the noninteracting free systems. The many-body states are \footnote{Throughout this paper, the Bloch Hamiltonian under consideration is labeled by the momentum \(p\). For notational simplicity, the same label \(p\) is also used to denote the corresponding single-particle eigenstate, i.e., \(|\psi_{p}\rangle\). No ambiguity arises from this identification.}
\begin{align}
    \ket{n}=\mathscr{P}_{B/F}\prod_{p\in\mathrm{filled}}\ket{\psi_{p}},
\end{align}
with the energy $E_{n}=\sum_{p\in\mathrm{filled}}\varepsilon_{p}$, where $\ket{\psi_{p}}$ and $\varepsilon_{p}$ are the single-particle eigenstates and eigenenergy of $\hat{H}$, respectively. Here \(\mathscr{P}_{B}\) denotes symmetrization for bosons, while \(\mathscr{P}_{F}\) denotes antisymmetrization for fermions, including the permutation sign. It constrains $\braket{n|\hat{c}_{p}|m}$ non-vanishing only when $\ket{m}$ contains one more single-particle (hole) state than $\ket{n}$, i.e., $E_{n}-E_{m}=\mp\varepsilon_{p}$. Therefore, the free fermionic (bosonic) retarded and advanced Green's functions can be expressed as 
\begin{align}
    G^{(0)}_{ret}(p,\omega)&=-i\frac{1}{Z}\sum_{n,m}e^{-\beta E_{n}}\int_{0}^{+\infty}\mathrm{d}t e^{i\omega t}\left[e^{i(E_{n}-E_{m})t}\braket{n|\hat{c}_{p}|m}\braket{m|c^{\dagger}_{p}|n}+ e^{-i(E_{n}-E_{m})t}\braket{n|c^{\dagger}_{p}|m}\braket{m|\hat{c}_{p}|n} \right]\nonumber\\
    &=-\frac{1}{Z}\sum_{n,m}e^{-\beta E_{n}} \left[\frac{\Theta(\varepsilon_{p})e^{i(\omega-\varepsilon_{p}+i\delta) t}\Big|_{0}^{+\infty}}{\omega-\varepsilon_{p}+i\delta}\left|\braket{n|\hat{c}_{p}|m}\right|^{2}\pm \frac{\Theta(-\varepsilon_{p})e^{i(\omega+\varepsilon_{p}+i\delta) t}\Big|_{0}^{+\infty}}{\omega+\varepsilon_{p}+i\delta}\left|\braket{n|\hat{c}_{p}^{\dagger}|m}\right|^{2}\right]\nonumber\\
    &=\frac{1}{Z}\sum_{n,m}e^{-\beta E_{n}} \left[\frac{\Theta(\varepsilon_{p})\left|\braket{n|\hat{c}_{p}|m}\right|^{2}}{\omega-\varepsilon_{p}+i\delta}\pm \frac{\Theta(-\varepsilon_{p})\left|\braket{n|\hat{c}_{p}^{\dagger}|m}\right|^{2}}{\omega+\varepsilon_{p}+i\delta}\right],
\end{align}
\begin{align}
    G^{(0)}_{adv}(p,\omega)&=i\frac{1}{Z}\sum_{n,m}e^{-\beta E_{n}}\int_{0}^{+\infty}\mathrm{d}t e^{-i\omega t}\left[e^{-i(E_{n}-E_{m})t}\braket{n|\hat{c}_{p}|m}\braket{m|c^{\dagger}_{p}|n}+ e^{i(E_{n}-E_{m})t}\braket{n|c^{\dagger}_{p}|m}\braket{m|\hat{c}_{p}|n} \right]\nonumber\\
    &=-\frac{1}{Z}\sum_{n,m}e^{-\beta E_{n}} \left[\frac{\Theta(\varepsilon_{p})e^{-i(\omega-\varepsilon_{p}+i\delta) t}\Big|_{0}^{+\infty}}{\omega-\varepsilon_{p}+i\delta}\left|\braket{n|\hat{c}_{p}|m}\right|^{2}\pm \frac{\Theta(-\varepsilon_{p})e^{-i(\omega+\varepsilon_{p}-i\delta) t}\Big|_{0}^{+\infty}}{\omega+\varepsilon_{p}-i\delta}\left|\braket{n|\hat{c}_{p}^{\dagger}|m}\right|^{2}\right]\nonumber\\
    &=\frac{1}{Z}\sum_{n,m}e^{-\beta E_{n}} \left[\frac{\Theta(\varepsilon_{p})\left|\braket{n|\hat{c}_{p}|m}\right|^{2}}{\omega-\varepsilon_{p}-i\delta}\pm \frac{\Theta(-\varepsilon_{p})\left|\braket{n|\hat{c}_{p}^{\dagger}|m}\right|^{2}}{\omega+\varepsilon_{p}-i\delta}\right],
\end{align}
where $\omega \mp \varepsilon_{p}$ indicate particle and hole contributions, respectively.
At zero temperature, the summation over $\ket{n}$ reduces to the ground state up to the Fermi level for fermions,
\begin{align}
    G^{(0)}_{ret}(p,\omega)=\frac{\Theta(\varepsilon_{p})}{\omega-\varepsilon_{p}+i\delta}\pm \frac{\Theta(-\varepsilon_{p})}{\omega+\varepsilon_{p}+i\delta},\\
    G^{(0)}_{adv}(p,\omega)=\frac{\Theta(\varepsilon_{p})}{\omega-\varepsilon_{p}-i\delta}\pm \frac{\Theta(-\varepsilon_{p})}{\omega+\varepsilon_{p}-i\delta}.
\end{align}
When considering the Green's function with respect to the vacuum ground state $\ket{0}$, we obtain
\begin{align}
    G_{ret}^{(0)}(p,\omega)=\frac{1}{\omega-\varepsilon_{p}+i\delta},\\
    G_{adv}^{(0)}(p,\omega)=\frac{1}{\omega-\varepsilon_{p}-i\delta}.
\end{align}
For bosons, the corresponding zero-temperature expressions are
\begin{align}
    G_{ret}^{(0)}(p,\omega)=\frac{1}{\omega-\varepsilon_{p}+i\delta}-\frac{1}{\omega+\varepsilon_{p}+i\delta}=\frac{2\varepsilon_{p}}{\omega^{2}-\varepsilon_{p}^{2}+i\delta},\\
    G_{adv}^{(0)}(p,\omega)=\frac{1}{\omega-\varepsilon_{p}-i\delta}-\frac{1}{\omega+\varepsilon_{p}-i\delta}=\frac{2\varepsilon_{p}}{\omega^{2}-\varepsilon_{p}^{2}-i\delta}.
\end{align}
In the above discussion, possible internal indices have been omitted for clarity; when present, the Green's function should be understood as a matrix in the corresponding internal space. See Appendix \ref{app-Internal} for further discussion.

\subsection{Generalization of Green's function in non-Hermitian systems}
We aim to generalize the retarded (advanced) Green's functions to non-Hermitian systems, which are characterized by biorthogonal eigenstates,
\begin{align}
    \label{eqbiorth}
    \hat{H}\ket{mR}&=E_{m}\ket{mR},\nonumber\\
    \hat{H}^{\dagger}\ket{mL}&=E_{m}^{*}\ket{mL},
\end{align}
where the eigenstates are understood in a general sense and may correspond to either many-body or single-particle Hamiltonians.
In this framework, the expectation value of an operator $\hat{\mathcal{O}}$ is defined as $\braket{mL|\hat{\mathcal{O}}|mR}$. The completeness and the biorthogonality condition in the Hilbert space are given by $\sum_{m}\ket{mR}\bra{mL}=\boldsymbol{1}$ and $\braket{nL|mR}=\delta_{nm}$, respectively. Nevertheless, we define the fermionic (bosonic) operators in the Heisenberg picture as $\hat{c}_{p}(t)=e^{i\hat{H}t}\hat{c}_{p}e^{-i\hat{H}t},\hat{c}_{p}^{\dagger}(t)=e^{i\hat{H}t}\hat{c}_{p}^{\dagger}e^{-i\hat{H}t}$, rather than $\hat{c}_{p}(t)=e^{i\hat{H}^{\dagger}t}\hat{c}_{p}e^{-i\hat{H}t},\hat{c}_{p}^{\dagger}(t)=e^{i\hat{H}^{\dagger}t}\hat{c}_{p}^{\dagger}e^{-i\hat{H}t}$. This choice preserves the standard form of expectation values and equations of motion \cite{yang2023complex}. In accordance with the definitions in Eqs. (\ref{eqmatsubara})-(\ref{eqdefadv}), the Matsubara and retarded (advanced) Green's functions can be defined and expressed in the spectral representation as
\begin{align}
    \mathscr{G}_{NH}(p,\tau)&=-\frac{\mathrm{Tr}\left[e^{-\beta \hat{H}}\hat{c}_{p}(\tau)c^{\dagger}_{p}(0)\right]}{\mathrm{Tr}\left[e^{-\beta \hat{H}}\right]}\nonumber\\
    &=-\frac{1}{\mathscr{Z}}\sum_{n,m}e^{-\beta E_{n}}e^{(E_{n}-E_{m})\tau}\braket{nL|\hat{c}_{p}|mR}\braket{mL|c^{\dagger}_{p}|nR}, \label{eqnhmas} \\
    \mathcal{G}_{ret}(p,t-t')
    &=-i\Theta(t-t')\frac{\mathrm{Tr}\left\{e^{-\beta \hat{H}}\left[\hat{c}_{p}(t)c^{\dagger}_{p}(t')\pm c^{\dagger}_{p}(t')\hat{c}_{p}(t)\right]\right\}}{\mathrm{Tr}\left[e^{-\beta \hat{H}}\right]}\nonumber\\
    &=-i\frac{1}{Z}\Theta(t-t')\sum_{n,m}e^{i(E_{n}-E_{m})(t-t')}\braket{nL|\hat{c}_{p}|mR}\braket{mL|c^{\dagger}_{p}|nR}\left(e^{-\beta E_{n}}\pm e^{-\beta E_{m}} \right), \label{eqnhret}\\
    \mathcal{G}_{adv}(p,t-t')&=i\Theta(t'-t)\frac{\mathrm{Tr}\left\{e^{-\beta \hat{H}}\left[\hat{c}_{p}(t)c^{\dagger}_{p}(t')\pm c^{\dagger}_{p}(t')\hat{c}_{p}(t)\right]\right\}}{\mathrm{Tr}\left[e^{-\beta \hat{H}}\right]}\nonumber\\
    &=i\frac{1}{Z}\Theta(t'-t)\sum_{n,m}e^{i(E_{n}-E_{m})(t-t')}\braket{nL|\hat{c}_{p}|mR}\braket{mL|c^{\dagger}_{p}|nR}\left(e^{-\beta E_{n}}\pm e^{-\beta E_{m}} \right), \label{eqnhadv}
\end{align}
where $\mathscr{Z}$ and $Z$ denote the partition functions associated with the Matsubara and retarded (advanced) Green's function, respectively.

However, owing to the complex-valued nature of the eigenenergies $E_{n}$, the analytic continuation from $\mathscr{G}_{NH}$ to $\mathcal{G}_{ret}$ ($\mathcal{G}_{adv}$) in frequency space becomes subtle in non-Hermitian systems. We consider noninteracting free systems, for which the right (left) many-body eigenstates take the form
\begin{align}
    \ket{nR}=\mathscr{P}_{B/F}\prod_{p\in\mathrm{filled}}\ket{\psi_{p}^{R}},\\
    \bra{nL}=\mathscr{P}_{B/F}\prod_{p\in\mathrm{filled}}\bra{\psi_{p}^{L}},
\end{align}
with the corresponding many-body eigenenergy given by $E_{n}=\sum_{p\in\mathrm{filled}}\varepsilon_{p}$. Here, $\ket{\psi_{p}^{R}}$ ($\bra{\psi_{p}^{L}}$) and $\varepsilon_{p}$ denote the single-particle right (left) eigenstates and eigenenergies of $\hat{H}$, respectively. Moreover, the matrix element $\braket{nL|\hat{c}_{p}|mR}\braket{mL|c^{\dagger}_{p}|nR}$ is nonvanishing only when $E_{n}-E_{m}=-\varepsilon_{p}$, corresponding to the energy of a single-particle right (left) eigenstate.
The frequency-space forms of $\mathcal{G}_{ret}(p,t)$  and $\mathcal{G}_{adv}(p,t)$ take the convergence of the integral of the frequency Fourier transformation 
\begin{align}
    \mathcal{G}^{(0)}_{ret}(p,\omega)&=-i\frac{1}{Z}\sum_{n,m}\braket{nL|\hat{c}_{p}|mR}\braket{mL|c^{\dagger}_{p}|nR}\left(e^{-\beta E_{n}}\pm e^{-\beta E_{m}} \right)\int_{0}^{+\infty}\mathrm{d}t e^{i\omega t}e^{i(E_{n}-E_{m})t}\nonumber\\
    &=-\sum_{n,m}e^{-\beta E_{n}}\braket{nL|\hat{c}_{p}|mR}\braket{mL|c^{\dagger}_{p}|nR}\frac{1\pm e^{-\beta \varepsilon_{p}}}{\omega- \varepsilon_{p}}\lim_{T\rightarrow +\infty}\left[e^{i(\omega- \varepsilon_{p})T}-1\right],\\
    \mathcal{G}^{(0)}_{adv}(p,\omega)&=i\frac{1}{Z}\sum_{n,m}\braket{nL|\hat{c}_{p}|mR}\braket{mL|c^{\dagger}_{p}|nR}\left(e^{-\beta E_{n}}\pm e^{-\beta E_{m}} \right)\int_{0}^{+\infty}\mathrm{d}t e^{-i\omega t}e^{-i(E_{n}-E_{m})t} \nonumber\\
    &=-\sum_{n,m}e^{-\beta E_{n}}\braket{nL|\hat{c}_{p}|mR}\braket{mL|c^{\dagger}_{p}|nR}\frac{1\pm e^{-\beta \varepsilon_{p}}}{\omega- \varepsilon_{p}}\lim_{T\rightarrow +\infty}\left[e^{-i(\omega- \varepsilon_{p})T}-1\right],
\end{align}
which are determined by $\mathrm{Im}\left[E_{n}-E_{m}\right]=-\mathrm{Im}\left[\varepsilon_{p}\right]$, that is, the integral converges (divergences) if $\mathrm{Im}\left[\varepsilon_{p}\right]<0$ ($>0$) or $\mathrm{Im}\left[\varepsilon_{p}\right]>0$ ($<0$) for $\mathcal{G}^{(0)}_{ret}(p,\omega)$ or $ \mathcal{G}^{(0)}_{adv}(p,\omega)$, regardless of the infinitesimal $i\delta$. Therefore, the global analytic continuation of the Matsubara Green's function becomes subtle in non-Hermitian systems. 

\begin{figure}
    \centering
    \includegraphics[width = 0.9\linewidth]{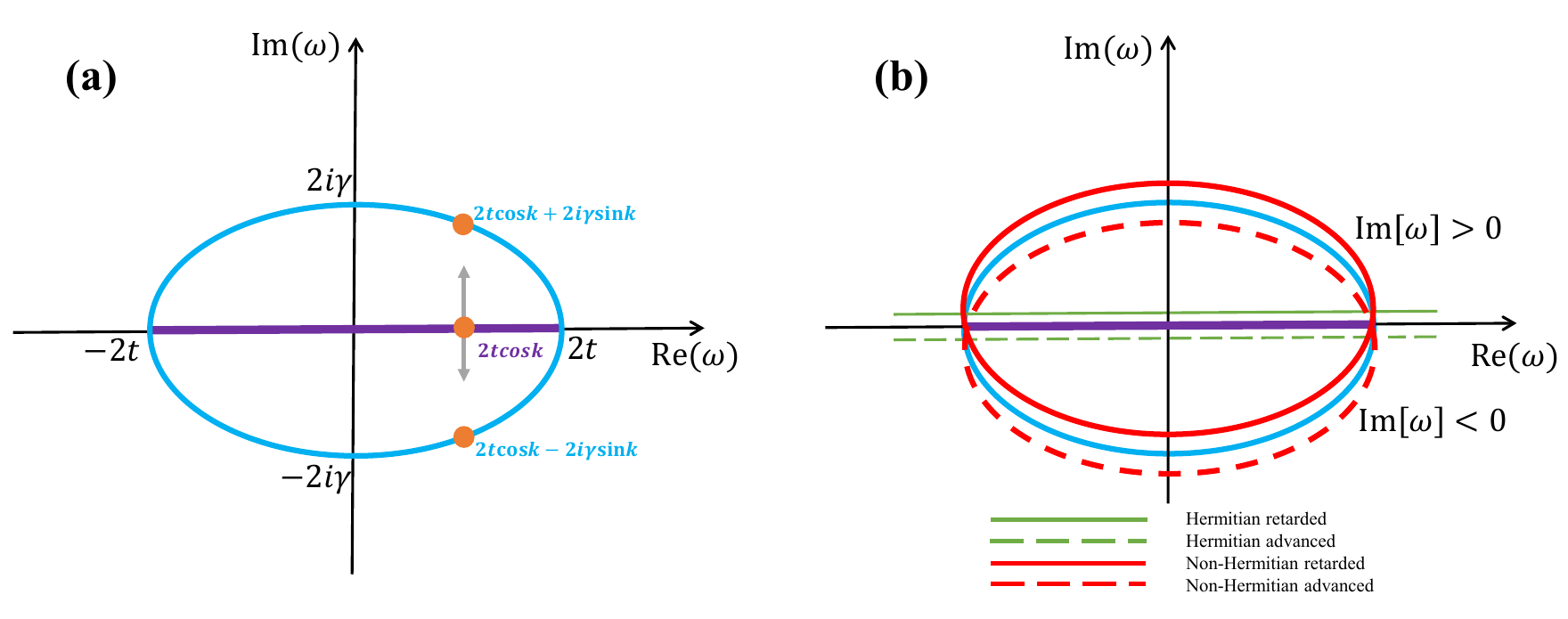}
    \caption{(a) Spectrum of the HN model with $\gamma \neq 0$ (light blue) and $\gamma=0$ (purple) under the PBC. (b) Analytical continuation paths of $\mathcal{G}_{ret}(p,\omega)$ (solid) and $\mathcal{G}_{adv}(p,\omega)$ (dashed). The green and red paths correspond to the Hermitian and non-Hermitian scenarios, respectively.}
    \label{fig-spechnsplit}
\end{figure}

To address the subtle issues associated with the analytic continuation, we consider the 1D HN model as an illustrative example, whose Bloch Hamiltonian under periodic boundary condition (PBC) reads
\begin{equation}
    \label{hataninelsonham}
    H(k)=2t\cos{k}+2i\gamma\sin{k}.
\end{equation}
A point on the Hermitian-limit dispersion $E(k_0)=2t\cos k_0$, lying on the real axis of the complex plane, bifurcates into two complex energies $2t\cos k_0 \pm 2i\gamma\sin k_0$ on the elliptical spectrum of the periodic HN model, as illustrated by purple line and light blue ellipse in Fig.~\ref{fig-spechnsplit}(a). From an intuitive perspective, in the Hermitian case, the analytic continuations defining $\mathcal{G}^{(0)}_{ret}(p,\omega)$ and $\mathcal{G}^{(0)}_{adv}(p,\omega)$ correspond to infinitesimal upward and downward shifts of the real energy axis, respectively, as illustrated by the green solid and dashed lines in Fig.~\ref{fig-spechnsplit}(b). As a result, for any frequency $\omega$ lying on the green solid or dashed line, an infinitesimal imaginary shift $\pm i\delta$ relative to the real spectrum (shown in purple) is sufficient to ensure the convergence of the Fourier transform from the time to the frequency domain for the retarded and advanced Green's functions, thereby guaranteeing the validity of the analytic continuation. However, for a non-Hermitian spectrum forming an ellipse in the complex plane, such a globally defined analytic continuation path is no longer possible \footnote{One may formally choose a contour far above or below the spectrum in the complex plane, but the resulting Green's function no longer admits a physical interpretation in terms of a spectral function extracted from its imaginary part, particularly for noninteracting systems.}. Our strategy is to deform the integration path by shifting the spectrum upward or downward from the elliptical spectrum by an infinitesimal amount $\delta$ [red solid and dashed lines in Fig.~\ref{fig-spechnsplit}(b)]. Along such a path, each frequency point $\omega$ is only physically meaningful with respect to the spectral points lying infinitesimally below (above) it. In other words, we focus on the convergent retarded (advanced) Green's function $\mathcal{G}^{(0)}_{ret}(p,\omega)$ [$\mathcal{G}^{(0)}_{adv}(p,\omega)$] for fixed $\omega$ and $\varepsilon_p$, satisfying $\mathrm{Im}[\omega-\varepsilon_p]=\pm \delta$ respectively.
The zero-temperature free retarded (advanced) Green's function
\begin{align}
    \mathcal{G}^{(0)}_{ret}(p,\omega)&=-\frac{1\pm e^{-\beta \varepsilon_{p}}}{\omega- \varepsilon_{p}+i\delta}\lim_{T\rightarrow +\infty}\left[e^{i(\omega- \varepsilon_{p}+ i\delta)T}-1\right]=\frac{1\pm e^{-\beta \varepsilon_{p}}}{\omega-\varepsilon_{p}+ i\delta},\\
    \mathcal{G}^{(0)}_{adv}(p,\omega)&=-\frac{1\pm e^{-\beta \varepsilon_{p}}}{\omega- \varepsilon_{p}-i\delta}\lim_{T\rightarrow +\infty}\left[e^{-i(\omega- \varepsilon_{p}- i\delta)T}-1\right]=\frac{1\pm e^{-\beta \varepsilon_{p}}}{\omega-\varepsilon_{p}- i\delta},
\end{align}
are convergent for $\omega=\varepsilon_{p}$. Similarly, when we consider Green's function for fermions with vacuum ground state, the hole's contributions with $\mathrm{Re}\left[\varepsilon_{p}\right]<0$ do not exist, and
\begin{align}
    \label{eqnhretgreen-ac}
    \mathcal{G}_{ret}^{(0)}(p,\omega)&=-\frac{1}{\omega- \varepsilon_{p}+i\delta}\lim_{T\rightarrow +\infty}\left[e^{i(\omega- \varepsilon_{p}+ i\delta)T}-1\right]=\frac{1}{\omega-\varepsilon_{p}+ i\delta},\nonumber\\
    \mathcal{G}_{adv}^{(0)}(p,\omega)&=-\frac{1}{\omega- \varepsilon_{p}-i\delta}\lim_{T\rightarrow +\infty}\left[e^{-i(\omega- \varepsilon_{p}- i\delta)T}-1\right]=\frac{1}{\omega-\varepsilon_{p}- i\delta}.
\end{align}
The first equalities are valid for all $\omega$ and $\varepsilon_{p}$ with possible divergences, while the second equalities are convergent when $\omega$ is above (under) the corresponding $\varepsilon_{p}$ on the cyan loop in the upper or lower half complex plane [Fig.~\ref{fig-spechnsplit}(b)].
In the Matsubara formalism, the fermion operator of free systems $H_{0}=\sum_{p}\varepsilon_{p}\hat{c}_{p}^{\dagger}\hat{c}_{p}$ is 
\begin{align}
    \hat{c}_{p}(\tau)=e^{H_{0}\tau}\hat{c}_{p}e^{-H_{0}\tau}=e^{-\varepsilon_{p}\tau}\hat{c}_{p},
\end{align}
corresponding to the real-time counterpart $\hat{c}_{p}(t)=e^{iH_{0}t}\hat{c}_{p}e^{-iH_{0}t}$. The free Matsubara Green's function is 
\begin{align}
    \mathscr{G}^{(0)}(p,\tau)=-\braket{T_{\tau}\hat{c}_{p}(\tau)\hat{c}_{p}^{\dagger}}=-e^{-\varepsilon_{p}\tau}\left[\Theta(\tau)(1-n(\varepsilon_{p}))-\Theta(-\tau)n(\varepsilon_{p})\right],
\end{align}
and frequency Fourier transformation is 
\begin{align}
    \mathscr{G}(p,i\omega_{n})=\int_{0}^{\beta}\mathrm{d}\tau e^{i\omega_{n} \tau}\mathscr{G}^{(0)}(p,\tau)=\frac{1}{i\omega_{n}-\varepsilon_{p}},
\end{align}
where $n(\varepsilon_{p})=\frac{1}{e^{\beta\varepsilon_{p}}+1}$, $e^{i\omega_{n}\beta}=e^{i\frac{(2n+1)\pi}{\beta}}=-1$. With the above analytic continuation prescription, we conclude that Eq.~(\ref{eqnhretgreen-ac}) indeed corresponds to the analytic continuation of the Matsubara Green's function $\mathscr{G}(p,i\omega_n)$, with the continuation taken along frequency paths that ensure convergence. A similar discussion also applies to bosonic systems.

For a generic interacting many-body non-Hermitian system, the analytic continuation proceeds from Eqs.~(\ref{eqnhret}) and (\ref{eqnhadv}) by performing the continuation term by term for each pair of indices $(m,n)$ in Eq.~(\ref{eqnhmas}), followed by the summation over all contributions. Only those complex frequencies $\omega$ that ensure the convergence of all the Fourier integrals $\int_{0}^{+\infty} e^{i[\omega \pm (E_n - E_m)]t}\mathrm{d}t $ are admissible. This is in sharp contrast to the Hermitian case, where the retarded and advanced Green's functions are well defined for all real frequencies. We emphasize that, in the noninteracting case, choosing the frequency $\omega$ to be infinitesimally shifted above or below the free-particle spectrum is dictated by physical considerations, since frequencies far away from the spectrum do not carry physical meaning (e.g., for the DOS discussed below). In contrast, for interacting many-body non-Hermitian systems, it is generally impossible to define a global infinitesimal shift of $\omega$ relative to the intricate many-body spectrum, and any perturbative expansion must instead be performed in accordance with the convergence conditions of the time integrals. In this paper, we restrict our analysis to noninteracting systems described by quadratic-form Hamiltonians, including systems with impurities.

\subsection{Perturbation series with impurity}
The Green's functions discussed above are formulated within a translationally invariant framework in real space. For more general situations where translational symmetry is broken, one define the retarded and advanced Green's function directly in real space, 
\begin{align}
    \mathcal{G}_{ret}(x,x',t-t')&=-i\Theta(t-t')\braket{[c_{x}(t),c^{\dagger}_{x'}(t')]_{\pm}},\label{eqdefret} \\
    \mathcal{G}_{adv}(x,x',t-t')&=i\Theta(t'-t)\braket{[c_{x}(t),c^{\dagger}_{x'}(t')]_{\pm}},\label{eqdefadv}
\end{align}
where the breaking of translational invariance manifests itself in the fact that the Green's function is no longer a function of the coordinate difference $x-x'$, but instead depends on $x$ and $x'$ separately. As a consequence, the Green's function in momentum space is no longer diagonal in a single momentum $k$, but instead acquires off-diagonal components that couple different momenta. We focus on fermionic formulations in which spatial translational symmetry is broken, while time-translational invariance is preserved, i.e., 
\begin{align}
    \mathcal{G}_{ret}(k,k',t)&=-i\Theta(t)\braket{[c_{k}(t),c^{\dagger}_{k'}(0)]_{\pm}}=-i\frac{1}{Z}\Theta(t)\sum_{n,m}e^{i(E_{n}-E_{m})t}f_{nm}(k,k'), \\
    \mathcal{G}_{adv}(k,k',t)&=i\Theta(-t)\braket{[c_{k}(t),c^{\dagger}_{k'}(0)]_{\pm}}=i\frac{1}{Z}\Theta(-t)\sum_{n,m}e^{i(E_{n}-E_{m})t}f_{nm}(k,k'),
\end{align}
and we have simplified $f_{nm}(k,k')=\braket{nL|c_{k}|mR}\braket{mL|c^{\dagger}_{k'}|nR}\left(e^{-\beta E_{n}}\pm e^{-\beta E_{m}} \right)$, determined by the concrete system. The Fourier transform from momentum space to real space reads
\begin{align}
    \mathcal{G}_{ret}(x,x',t)&=\int\frac{\mathrm{d}k}{2\pi}\frac{\mathrm{d}k'}{2\pi}e^{i(kx-k'x')}\mathcal{G}_{ret}(k,k',t),\\
    \mathcal{G}_{adv}(x,x',t)&=\int\frac{\mathrm{d}k}{2\pi}\frac{\mathrm{d}k'}{2\pi}e^{i(kx-k'x')}\mathcal{G}_{adv}(k,k',t),
\end{align}

Consider a system whose Hamiltonian consists of a free part and an impurity perturbation,
\begin{align}
    \label{eqimpham}
    \hat{\mathcal{H}}=\sum_{k}\varepsilon_{k}c_{k}^{\dagger}c_{k}+\sum_{k,k'}U(k-k')c_{k'}^{\dagger}c_{k}.
\end{align}
The generic Matsubara Green's function reads
\begin{align}
\label{eqmat-generic}
    \mathscr{G}(k,k',\tau)=-\braket{T_{\tau}c_{k}(\tau)c_{k'}^{\dagger}(0)}.
\end{align}
Performing the perturbation expansion, we obtain (see Appendix \ref{app-derper} for details)
\begin{align}
    \mathscr{G}(k,k',i\omega_{n})=\sum_{n=0}^{+\infty}\mathscr{G}^{(n)}(k,k',i\omega_{n}),
\end{align}
where the $n$th-order contribution to $\mathscr{G}(k,k',i\omega_{n})$
\begin{align}
    \label{eqpersers}
    \mathscr{G}^{(0)}(k,k',i\omega_{n})&=\mathscr{G}^{(0)}(k,i\omega_{n})\delta_{kk'},\nonumber\\
    \mathscr{G}^{(n)}(k,k',i\omega_{n})&=\sum_{k_{1},\ldots,k_{n-1}}\mathscr{G}^{(0)}(k,i\omega_{n})U(k-k_{1})\mathscr{G}^{(0)}(k_{1},i\omega_{n})\ldots\mathscr{G}^{(0)}(k_{n-1},i\omega_{n})U(k_{n-1}-k')\mathscr{G}^{(0)}(k',i\omega_{n}), \quad n\geq 1.
\end{align}
Since the perturbation series in Eq.~(\ref{eqpersers}) involves only free Green's functions, $\mathscr{G}(k,k',i\omega_{n})$ can be analytically continued to the retarded (advanced) Green's function $\mathcal{G}_{ret}(k,k',\omega)$ [$\mathcal{G}_{adv}(k,k',\omega)$] following the procedure discussed above.

\section{Local density of state of non-Hermitian Hamiltonians}
The spectral function, defined as the imaginary part of the retarded Green's function 
\begin{align}
    \label{eqspectrumfree}
    A(k,\omega)=-2\mathrm{Im}\left[\mathcal{G}_{ret}(k,\omega)\right],
\end{align}
is a quantity of great importance \cite{mahan2000book}. 
In particular, in the noninteracting, translationally invariant case, it directly encodes the single-particle spectrum $E(k)$ through \footnote{Here the Dirac delta function and the infinitesimal $\delta$ are unambiguously distinguished by their contextual roles.}
\begin{align}
    \label{eqnhretgreen-def}
    \mathcal{G}_{ret}^{(0)}(k,\omega)=\frac{1}{\omega-E(k)+ i\delta}=\mathcal{P}\frac{1}{\omega-E(k)}-i\pi \delta(\omega-E(k)),
\end{align}
where $\mathcal{P}$ denotes the Cauchy principal value. Consequently,
\begin{align}
    \delta(\omega-E(k))=-\frac{1}{\pi}\mathrm{Im}\left[\mathcal{G}_{ret}^{(0)}(k,\omega)\right],
\end{align}
which also gives the DOS,
\begin{align}
    g(\omega)=\int \frac{dk}{2\pi}\delta(\omega-E(k))=\frac{1}{2\pi}\int \frac{dk}{2\pi}A(k,\omega).
\end{align}

When translational symmetry is broken, the LDOS in real space is defined as
\begin{align}
    \label{eqgeneldos}
    \varrho(x,\omega)&=-\frac{1}{\pi}\mathrm{Im}\left[\mathcal{G}_{ret}(x,x,\omega)\right],
\end{align}
and the DOS can be expressed as (see Appendix \ref{app-III} for details)
\begin{align}
    g(\omega)&=\sum_{x}\varrho(x,\omega).
\end{align} 
Generalizing to the non-Hermitian single-band case, the DOS can be given by
\begin{align}
    g(\omega)=\int\frac{\mathrm{d}\omega\mathrm{d}S_{\omega}}{(2\pi)^{d}\left(\nabla_{k}\omega\right)}\delta(\left|\omega-E(k)\right|),
\end{align}
where $\int\mathrm{d}S_{\omega}$ denotes the equal-frequency-surface integral.
In 1D systems, it reduces to 
\begin{align}
    g^{(0)}(\omega)=\int\frac{\mathrm{d}k}{2\pi}\delta(\left|\omega-E(k)\right|).
\end{align}
which is in fact a sum over the equal-energy points satisfying $\omega=E(k_i)$.

The noninteracting (or non-impurity) Green's function at zero temperature is
\begin{align}
    \label{eqnhretgreen}
    \mathcal{G}_{ret}^{(0)}(k,\omega)&=-\frac{1}{\omega- E(k)+i\delta}\lim_{T\rightarrow +\infty}\left[e^{i(\omega- E(k)+ i\delta)T}-1\right]=\frac{1}{\omega-E(k)+ i\delta},\nonumber\\
    \mathcal{G}_{adv}^{(0)}(k,\omega)&=-\frac{1}{\omega- E(k)-i\delta}\lim_{T\rightarrow +\infty}\left[e^{-i(\omega- E(k)- i\delta)T}-1\right]=\frac{1}{\omega-E(k)- i\delta}.
\end{align}
The first equalities validate for all $\omega$ value, while the second only apply to $\omega=E(k)$, giving
\begin{align}
    \mathcal{G}_{ret}^{(0)}(k,\omega)&=\frac{1}{\left|\omega-E(k)\right|e^{i\theta(k,\omega)}+i\delta}\approx \frac{1}{\left|\omega-E(k)\right|+i\delta}=\mathcal{P}\frac{1}{\left|\omega-E(k)\right|}-i\pi \delta(\left|\omega-E(k)\right|),\\
    \mathcal{G}_{adv}^{(0)}(k,\omega)&=\frac{1}{\left|\omega-E(k)\right|e^{i\theta(k,\omega)}-i\delta}\approx \frac{1}{\left|\omega-E(k)\right|-i\delta}=\mathcal{P}\frac{1}{\left|\omega-E(k)\right|}+i\pi \delta(\left|\omega-E(k)\right|),
\end{align}
In other word, 
\begin{align}
    \delta(\left|\omega-E(k)\right|)=-\frac{1}{\pi}\mathrm{Im}\left[\mathcal{G}_{ret}^{(0)}(k,\omega)\right]=\frac{1}{\pi}\mathrm{Im}\left[\mathcal{G}_{adv}^{(0)}(k,\omega)\right],
\end{align}
and,
\begin{align}
    g^{(0)}(\omega)=\int\frac{\mathrm{d}k}{2\pi}\left(-\frac{1}{\pi}\mathrm{Im}\left[\mathcal{G}_{ret}^{(0)}(k,\omega)\right]\right)=\int\frac{\mathrm{d}k}{2\pi}\left(\frac{1}{\pi}\mathrm{Im}\left[\mathcal{G}_{adv}^{(0)}(k,\omega)\right]\right)=\frac{1}{2\pi}\int\frac{\mathrm{d}k}{2\pi}A^{(0)}(k,\omega),
\end{align}
where $A^{(0)}(k,\omega)=-2\mathrm{Im}\left[\mathcal{G}_{ret}^{(0)}(k,\omega)\right]=2\mathrm{Im}\left[\mathcal{G}_{adv}^{(0)}(k,\omega)\right]$ is the spectral function. Moreover, the LDOS of noninteracting systems (diagonalized in the single-particle level) can also be defined in the continuous coordinate space (denoted by $r$) 
\begin{align}
    \varsigma^{(0)}(r,\omega)=\int\frac{\mathrm{d}k}{2\pi}\delta(\left|\omega-E(k)\right|)\psi^{*}_{k}(r)\psi_{k}(r).
\end{align}
The Bloch state is $\psi_{k}(r)=\frac{1}{\sqrt{L}}\sum_{x} e^{-ikx}W(x-r)$, where $L$ denotes the length of the 1D chain (with lattice constant $1$), and $W(x-r)$ is the Wannier function of the coordinate $r$ localized at lattice site $x$, leading to (see Appendix \ref{app-III} for details) 
\begin{align}
    g^{(0)}(\omega)=\int\mathrm{d}r\varsigma^{(0)}(r,\omega).
\end{align}
The LDOS at the lattice site $X$ in the Wannier representation can also be written as
\begin{align}
    \varrho^{(0)}(x,\omega)&=\int\frac{\mathrm{d}k}{2\pi}\frac{\mathrm{d}k'}{2\pi}\delta(\left|\omega-E(k)\right|)e^{i(k-k')x}\delta_{kk'}\nonumber\\
    &=\mp\frac{1}{\pi}\mathrm{Im}\left[\int\frac{\mathrm{d}k}{2\pi}\frac{\mathrm{d}k'}{2\pi}\left(\mathcal{G}_{\mp}^{(0)}(k,\omega)\right)e^{i(k-k')x}\delta_{kk'}\right]\nonumber\\
    &=\int\frac{\mathrm{d}k}{2\pi L}\left(\mp\frac{1}{\pi}\mathrm{Im}\left[\mathcal{G}_{\mp}^{(0)}(k,\omega)\right]\right)\nonumber\\
    &=\frac{1}{2\pi L}\int\frac{\mathrm{d}k}{2\pi }A^{(0)}(k,\omega),
\end{align}
where, for later convenience, we relabel $\mathcal{G}_{ret}$ ($\mathcal{G}_{adv}$) as $\mathcal{G}_{\mp}$. Accordingly,
\begin{align}
    g^{(0)}(\omega)=\sum_{x} \varrho^{(0)}(x,\omega)=\frac{1}{2\pi}\int\frac{\mathrm{d}k}{2\pi }A^{(0)}(k,\omega).
\end{align}
This shows that in a free system the LDOS is uniformly distributed over all lattice sites.
Note that in the noninteracting (impurity-free) case, the generalized Green's function is diagonal in momentum space, $\mathcal{G}^{(0)}_{\mp}(k,k',\omega)=\mathcal{G}_{\mp}^{(0)}(k,\omega)\delta_{kk'}$. We therefore generalize the LDOS to interacting (or impurity) systems as
\begin{align}
    \varrho(x,\omega)=\mp\frac{1}{\pi}\mathrm{Im}\left[\int\frac{\mathrm{d}k}{2\pi}\frac{\mathrm{d}k'}{2\pi}\left(\mathcal{G}_{\mp}(k,k',\omega)\right)e^{i(k-k')x}\right],
\end{align}
which satisfies $\sum_{x}\varrho(x,\omega)=g(\omega)$. In the non-free case, the LDOS thus acquires contributions from the off-diagonal momentum-space Green's function elements.

\section{LDOS in Hatano-Nelson model}
In this section, we apply the HN model in Eq. (\ref{hataninelsonham}) with delta impurity $V(x)=LU\delta(x-r_{0})$ located at site $r_{0}$, i.e., $\hat{V}=\sum_{k,k'}U(k-k')c_{k'}^{\dagger}c_{k}, U(k-k')=Ue^{i(k-k')r_{0}}$, to show the to illustrate the calculation of the LDOS. In subsections A and B, we present in detail the Hermitian-limit results and the general results of this model, respectively.

\subsection{LDOS in Hermitian limit}
In the Hermitian limit, the energy band is $h(k)=2t\cos k=t(\beta+\beta^{-1}), \beta=e^{ik}$, and the free retarded (advanced) Green's functions are 
\begin{align}
    \label{freegreen}
    G^{(0)}_{\mp}(k,\omega)&=\frac{1}{\omega-h(k)\pm i\delta},\\
    G^{(0)}_{\mp}(\beta,\omega)&=\frac{1}{\omega-h(\beta)\pm i\delta}.
\end{align}
Through the generalized analytical continuation of Matsubara Green's function in Eq. (\ref{eqpersers}), we obtain the perturbation series of full retarded (advanced) Green's function,
\begin{align}
    G_{\mp}(k,k',\omega)=G^{(0)}_{\mp}(k,\omega)\delta_{k,k'}+e^{i(k-k')r_{0}}G^{(0)}_{\mp}(k,\omega)T_{\pm}(\omega)G^{(0)}_{\mp}(k',\omega),
\end{align}
where $T_{\mp}(\omega)=\frac{U}{1-U\sum_{k}G^{(0)}_{\mp}(k,\omega)}$ (see Appendix \ref{app-IV} for detailed derivation). Transform to real space with lattice site,
\begin{align}
    \label{eqrealfullgreen}
    G_{\mp}(x,x',\omega)&=\int_{-\pi}^{\pi}\frac{\mathrm{d} k}{2\pi}\frac{\mathrm{d} k'}{2\pi}e^{ikx-ik'x'}G_{\mp}(k,k',\omega)\nonumber\\
    &=\int_{-\pi}^{\pi}\frac{\mathrm{d} k}{2\pi}\frac{\mathrm{d} k'}{2\pi}\beta^{x}\beta'^{-x'}\left[G^{(0)}_{\mp}(\beta,\omega)\delta_{k,k'}+\beta^{r_{0}}\beta'^{-r_{0}}G^{(0)}_{\mp}(\beta,\omega)T_{\mp}(\omega)G^{(0)}_{\mp}(\beta',\omega)\right].
\end{align}

\begin{figure}
    \centering
    \includegraphics[width = 0.6\linewidth]{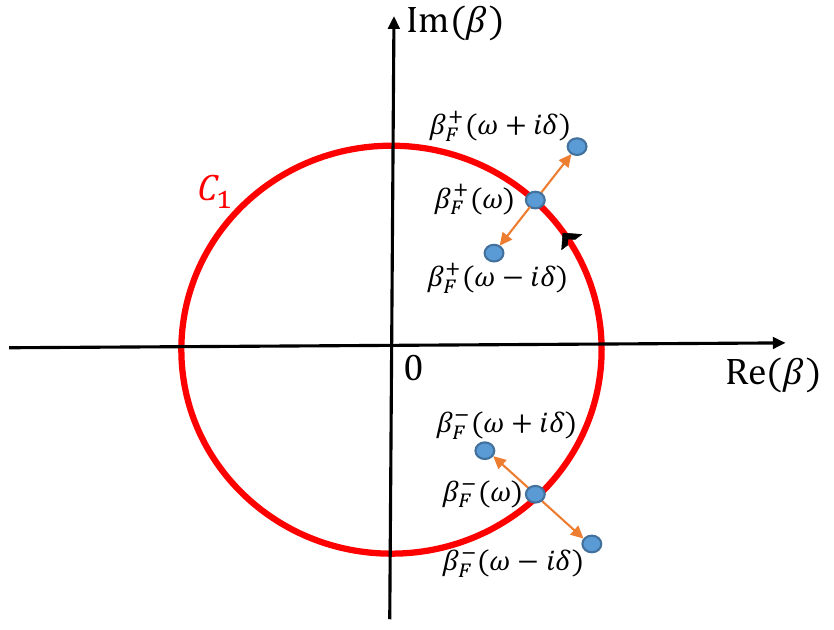}
    \caption{Integration contour $C_{1}$ (red circle) in the complex-$\beta$ plane, together with the poles $\beta_F^{\pm}(\omega)$ and their displaced positions $\beta_F^{\pm}(\omega \pm i\delta)$. The arrows indicate the direction of the displacement as $\omega \rightarrow \omega \pm i \delta$.}
    \label{fig-hercont}
\end{figure}

The first term of Eq. (\ref{eqrealfullgreen}) is the free Green's function ($U=0$),
\begin{align}
    G_{\mp}^{(0)}(x,x',\omega)=\lim_{T\rightarrow +\infty}\frac{1}{L}\oint_{C_{1}}\frac{\mathrm{d} \beta}{2\pi i}\beta^{x-x'}\frac{1}{t(\beta^{2}-\frac{\omega\pm i\delta}{t}\beta+1)}\left[e^{\pm i(\omega- h(\beta)\pm i\delta)T}-1\right].
\end{align}
If we set $\beta_{F}=e^{ik_{F}}$ with $\omega=2t\cos k_{F}$ and $k_{F}>0$ \footnote{Throughout, the first Brillouin zone is taken to be $[-\pi,\pi]$.}, then $\omega+ i\delta$ pushes $\beta_{F}$ ($\beta_{F}^{-1}$) leaving (entering) the unit circle $C_{1}$ in the complex plane (Fig. \ref{fig-hercont}), and $\omega- i\delta$ pushes $\beta_{F}$ ($\beta_{F}^{-1}$) entering (leaving) $C_{1}$. Note that $\beta_{F}^{\pm}$ are the poles of $\frac{1}{t(\beta^{2}-\frac{\omega\pm i\delta}{t}\beta+1)}$, thus,
\begin{align}
    G_{\mp}^{(0)}(x,x,\omega)&=\lim_{T\rightarrow +\infty}\frac{1}{L}\oint_{C_{1}}\frac{\mathrm{d} \beta}{2\pi i}\frac{1}{t(\beta-\beta_{F}^{+})(\beta-\beta_{F}^{-})}\left[e^{\pm i(\omega- h(\beta)\pm i\delta)T}-1\right]\nonumber\\
    &=\pm\lim_{T\rightarrow +\infty}\frac{1}{tL}\frac{1}{\beta_{F}^{-}-\beta_{F}^{+}}\left[e^{\pm i(\omega- h(\beta_{F}^{-})\pm i\delta)T}-1\right]\nonumber\\
    &=\pm \frac{1}{2 iLt\sin{k_{F}}},
\end{align}
which gives 
\begin{align}
    \rho^{(0)}(x,\omega)=\mp \frac{1}{\pi}\mathrm{Im}\left[G_{\mp}^{(0)}(x,x,\omega)\right]=\frac{1}{2\pi L t\sin{k_{F}}}.
\end{align}
Labeling $\beta_{F}^{\pm}=\beta_{F}^{\pm1}$, the single band of $h(k)$ is ``degenerate" at $k_{F}^{\pm}$, i.e., $\omega=h(k_{F}^{\pm})$. For $k_{F}^{+}$, $\rho^{(0)}(x,\omega)=-\frac{1}{\pi}\mathrm{Im}\left[G_{-}^{(0)}(x,x,\omega)\right]=\frac{1}{2\pi L t\sin{k_{F}^{+}}}$; for $k_{F}^{-}$, we can choose $\rho^{(0)}(x,\omega)=\frac{1}{\pi}\mathrm{Im}\left[G_{+}^{(0)}(x,x,\omega)\right]=-\frac{1}{2\pi L t\sin{k_{F}^{-}}}$. This choice of $G_{\mp}^{(0)}$ is convenient for generalizing to non-Hermitian case ($\gamma\neq 0$), where the spectrum splits into positive- and negative-imaginary parts corresponding to $k>0$ and $k<0$, respectively (Fig. \ref{fig-spechnsplit} (a)).

\begin{figure}
    \centering
    \includegraphics[width = 1\textwidth]{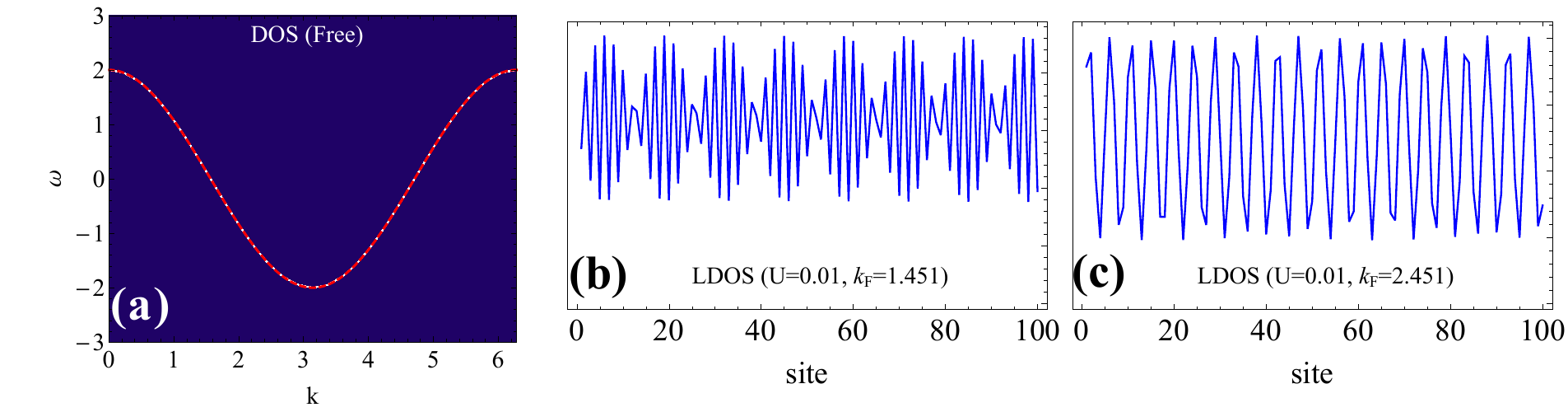}
    \caption{(a) Color map of the impurity-free spectral function for the single-band dispersion $E(k)=2t\cos k$ (red dashed line); white and dark blue correspond to nonzero and zero values, respectively. (b),(c) Real-space LDOS $\rho(x,\omega)$ with $U=0.01$ for two selected $k_{F}$ values, showing the impurity-induced spatial profile corresponding to the free single-particle eigenstate $\ket{k_{F}}$ at the Fermi energy. Since the LDOS is determined only up to an overall normalization factor, the vertical-axis scale is immaterial and is therefore not explicitly indicated.}
    \label{fig-density-her}
\end{figure}

Denote the first term of $G_{\mp}(x,x',\omega)$ as $G_{\mp}(x,x',\omega)_{1}=G^{(0)}_{\mp}(x,x',\omega)$, the second term with impurity contribution is 
\begin{align}
    G_{\mp}(x,x',\omega)_{2}&=\lim_{T,T'\rightarrow +\infty}\frac{T_{\mp}(\omega)}{t^{2}}\oint_{C_{1}}\frac{\mathrm{d} \beta}{2\pi i}\frac{\beta^{x+r_{0}}}{(\beta-\beta_{F}^{+})(\beta-\beta_{F}^{-})}\left[e^{\pm i(\omega- h(\beta)\pm i\delta)T}-1\right]\nonumber\\
    &\quad\times\oint_{C_{1}}\frac{\mathrm{d} \beta'}{2\pi i}\frac{\beta'^{-x'-r_{0}}}{(\beta'-\beta_{F}^{+})(\beta'-\beta_{F}^{-})}\left[e^{\pm i(\omega- h(\beta')\pm i\delta)T'}-1\right],
\end{align}
where $T_{\mp}(\omega)$ is given by (see Appendix \ref{app-IV} for details)
\begin{align}
   \label{tmatrixexp}
   T_{\mp}(\omega)=\frac{4t^{2}U\sin^{2}{k_{F}}\mp 2itU^{2}L\sin{k_{F}}}{4t^{2}\sin^{2}{k_{F}}+U^{2}L^{2}}.
\end{align}
Assume $x=x'$ and $x+r_{0}>0$, the pole(s) of $F_{1}(\beta)\equiv\frac{\beta^{x+r_{0}}}{(\beta-\beta_{F}^{+})(\beta-\beta_{F}^{-})}$ [$F_{2}(\beta')\equiv\frac{\beta'^{-x-r_{0}}}{(\beta'-\beta_{F}^{+})(\beta'-\beta_{F}^{-})}$] inside $C_{1}$ is (are) $\beta_{F}^{\mp}$ [$\beta_{F}^{\mp}$ and $0$] with $\omega\pm i\delta$.
The residue of $F_{1/2}(\beta)$ at $\beta_{F}^{\mp}$ are 
\begin{align}
\mathrm{Res}[F_{1}(\beta_{F}^{\mp})]&==\lim_{\beta\rightarrow \beta_{F}^{\mp}}{\left[(\beta-\beta_{F}^{\mp})F_{1}(\beta)\right]}=\frac{(\beta_{F}^{\mp})^{(x+r_{0})}}{\pm(\beta_{F}^{-}-\beta_{F}^{+})}=\frac{e^{\mp ik_{F}(x+r_{0})}}{\mp 2i\sin{k_{F}}}\nonumber,\\
\mathrm{Res}[F_{2}(\beta_{F}^{\mp})]&==\lim_{\beta\rightarrow \beta_{F}^{\mp}}{\left[(\beta-\beta_{F}^{\mp})F_{2}(\beta)\right]}=\frac{(\beta_{F}^{\pm})^{(x+r_{0})}}{\pm(\beta_{F}^{-}-\beta_{F}^{+})}=\frac{e^{\pm ik_{F}(x+r_{0})}}{\mp 2i\sin{k_{F}}}.
\end{align}
The residue of $F_{2}(\beta)$ at $\beta=0$ is (denote $m=x+r_{0}$) 
\begin{align}
    \label{highorres}
    \mathrm{Res}[F_{2}(0)]&=\lim_{\beta\rightarrow 0}{\left[\frac{1}{(m-1)!}\frac{\mathrm{d}^{m-1}}{\mathrm{d}\beta^{m-1}}\beta^{m}F_{2}(\beta)\right]}\nonumber\\
    &=\lim_{\beta\rightarrow 0}{\left[\frac{1}{(m-1)!}\frac{\mathrm{d}^{m-1}}{\mathrm{d}\beta^{m-1}}\frac{1}{(\beta-\beta_{F}^{+})(\beta-\beta_{F}^{-})}\right]}.
\end{align}
Applying mathematical induction, we obtain (see Appendix \ref{app-IV} for details) 
\begin{align}
    \mathrm{Res}[F_{2}(0)]=\frac{\sin{\left[k_{F}(x+r_{0})\right]}}{\sin{k_{F}}}.
\end{align}
Therefore, 
\begin{align}
    G_{\mp}(x,x,\omega)_{2}=\frac{U^{2}L\sin{\left[2k_{F}(x+r_{0})\right]}/2t\sin{k_{F}}-U\cos{\left[2k_{F}(x+r_{0})\right]}\pm iU^{2}L\cos{\left[2k_{F}(x+r_{0})\right]}/2t\sin{k_{F}}\pm iU\sin{\left[2k_{F}(x+r_{0})\right]}}{4t^{2}\sin^{2}{k_{F}}+U^{2}L^{2}},
\end{align}
thus, 
\begin{align}
    \mathrm{Im}\left[G_{\mp}(x,x,\omega)_{2}\right]=\frac{\pm U^{2}L\cos{\left[2k_{F}(x+r_{0})\right]}/2t\sin{k_{F}}\pm U\sin{\left[2k_{F}(x+r_{0})\right]}}{4t^{2}\sin^{2}{k_{F}}+U^{2}L^{2}}.
\end{align}
The LDOS is 
\begin{align}
    \rho(x,\omega)&=\mp\frac{1}{\pi}\mathrm{Im}\left[G_{\mp}(x,x,\omega)\right]\nonumber\\
    &=\pm\frac{1}{2 Lt \sin{k_{F}^{\pm}}}-\frac{1}{\pi}\frac{U^{2}L\cos{\left[2k_{F}(x+r_{0})\right]}/2t\sin{k_{F}}+U\sin{\left[2k_{F}(x+r_{0})\right]}}{4t^{2}\sin^{2}{k_{F}}+U^{2}L^{2}}\nonumber\\
    &=\frac{1}{2 Lt\sin{k_{F}}}-\frac{1}{\pi}\frac{U^{2}L\cos{\left[2k_{F}(x+r_{0})\right]}/2t\sin{k_{F}}+U\sin{\left[2k_{F}(x+r_{0})\right]}}{4t^{2}\sin^{2}{k_{F}}+U^{2}L^{2}},
\end{align}
where $G_{\mp}$ arrive at the same result.
Putting the impurity at $r_{0}=0$, we obtain the final LDOS
\begin{align}
    \label{hermitianldos}
    \rho(x,\omega)=\frac{1}{2\pi Lt\sin{k_{F}}}-\frac{1}{\pi}\frac{U^{2}L\cos{\left(2k_{F}x\right)}/2t\sin{k_{F}}+U\sin{\left(2k_{F}x\right)}}{4t^{2}\sin^{2}{k_{F}}+U^{2}L^{2}}.
\end{align}
The LDOS in Eq. (\ref{hermitianldos}) quantifies the modification of the single-band tight-binding dispersion $E(k)=2t\cos k$ induced by a single-site impurity, i.e., the modification of its first term. After summing over $x$, this bare term yields the spectral function of $-2\mathrm{Im}\left[1/\left(\omega-\cos k+i\delta\right)\right]$ the free system; Fig. \ref{fig-density-her}(a) shows precisely this case. Meanwhile, $\rho(x, \omega)$ itself characterizes the impurity-induced modification of the free single-particle eigenstate $\ket{k_{F}}$ at the Fermi energy, and its spatial distribution corresponds to that of the single-particle eigenstate up to an overall normalization factor, as shown in Figs. \ref{fig-density-her}(b) and \ref{fig-density-her}(c) for the LDOS at the two selected $k_{F}$ values.

\subsection{LDOS of non-Hermitian HN model}
We turn on the non-Hermiticity of HN model, $H(k)=2t\cos{k}+2i\gamma\sin{k}$, $t,\gamma>0$. The noninteracting Green's functions are
\begin{align}
    \mathcal{G}_{ret}^{(0)}(k,\omega)&=-\frac{1}{\omega- H(k)+i\delta}\lim_{T\rightarrow +\infty}\left[e^{i(\omega- H(k)+ i\delta)T}-1\right],\nonumber\\
    \mathcal{G}_{adv}^{(0)}(k,\omega)&=-\frac{1}{\omega- H(k)-i\delta}\lim_{T\rightarrow +\infty}\left[e^{-i(\omega- H(k)- i\delta)T}-1\right].
\end{align}
Given $\omega=2t\cos{k_{F}}+2i\gamma\sin{k_{F}}=(t+\gamma)\beta_{F}+(t-\gamma)\beta_{F}^{-1}$, where $\beta_{F}\equiv\beta_{F}^{+}=e^{ik_{F}}$, the characteristic equation is 
\begin{align}
    \label{eqcharac}
    \frac{t+\gamma}{\beta}\left(\beta^{2}-\frac{\omega}{t+\gamma}\beta+\frac{t-\gamma}{t+\gamma}\right)=0,
\end{align}
whose solutions are $\beta_{F}$ and $\frac{t-\gamma}{t+\gamma}\beta_{F}^{-1}\equiv r\beta_{F}^{-1}$. Note that $\omega\rightarrow \omega+i\delta$ renders $k\rightarrow k+i\Delta$, 
\begin{align}
    2t\cos{(k+i\Delta)}+2i\gamma\sin{(k+i\Delta)}&=2t\cos{k}\cos{(i\Delta)}-2t\sin{k}\sin{(i\Delta)}+2i\gamma\sin{k}\cos{(i\Delta)}+2i\gamma\cos{k}\sin{(i\Delta)}\nonumber\\
    &=2t\cos{k}\cosh{(\Delta)}+2i\gamma\sin{k}\cosh{(\Delta)}-2\gamma\cos{k}\sinh{(\Delta)}-2it\sin{k}\sinh{(\Delta)}\nonumber\\
    &\approx 2t\cos{k}+2i\gamma\sin{k}-2\gamma\Delta\cos{k}\Delta-2it\Delta\sin{k},
\end{align}
thus $i\delta=-2it\sin{k}\sinh{(\Delta)}\approx -2it\Delta\sin{k}$ leading to $\Delta<0$ ($\Delta>0$) for $k\in(0,\pi)$ ($k\in(-\pi,0)$), i.e., $k\rightarrow k\mp i\delta$, which means that the pole $\beta_{F}$ lies out (in) $C_{1}$ for $k_{F}>0$ ($k_{F}<0$) if $\omega\rightarrow \omega+i\delta$ (retarded); conversely, $\beta_{F}$ lies in (out) $C_{1}$ for $k_{F}>0$ ($k_{F}<0$) if $\omega\rightarrow \omega-i\delta$ (advanced). In addition, $r\beta_{F}^{-1}$ lies in (out) $C_{1}$ is determined by $\left|\frac{t-\gamma}{t+\gamma}\right|<1 (>1)$.
\begin{table}
    \renewcommand{\arraystretch}{2}
    \centering
    \scalebox{1.2}[1.2]{\begin{tabular}{c|c|c}
        \hline
        \hline
         poles in $C_{1}$ & $k_{F}>0$ ($\beta_{F}=e^{i|k_{F}|}$) & $k_{F}<0$ ($\beta_{F}=e^{-i|k_{F}|}$)  \\
         \hline
         $\omega+i\delta$ ($retarded$) & $r\beta_{F}^{-1}$ & $\beta_{F}$, $r\beta_{F}^{-1}$ \\
         \hline
         $\omega-i\delta$ ($advanced$) & $\beta_{F}$, $r\beta_{F}^{-1}$ & $r\beta_{F}^{-1}$  \\
         \hline
         \hline
    \end{tabular}}
    \caption{Summary of the poles of HN model enclosed by $C_{1}$.}
    \label{tab1}
\end{table}

The full Green's function with impurity is
\begin{align}
    \label{eqnhfullgreen}
    \mathcal{G}_{\mp}(k,k',\omega)=\mathcal{G}^{(0)}_{\mp}(k,\omega)\delta_{k,k'}+\beta^{r_{0}}\beta'^{-r_{0}}\mathcal{G}^{(0)}_{\mp}(k,\omega)T_{\mp}(\omega)\mathcal{G}^{(0)}_{\mp}(k',\omega).
\end{align}
Transforming to real space, we obtain
\begin{align}
    \label{eqnhrealfullgreen}
    \mathcal{G}_{\mp}(x,x',\omega)&=\int_{-\pi}^{\pi}\frac{\mathrm{d} k}{2\pi}\frac{\mathrm{d} k'}{2\pi}e^{ikx-ik'x'}\mathcal{G}_{\mp}(k,k',\omega)\nonumber\\
    &=\int_{-\pi}^{\pi}\frac{\mathrm{d} k}{2\pi}\frac{\mathrm{d} k'}{2\pi}\beta^{x}\beta'^{-x'}\left[\mathcal{G}^{(0)}_{\mp}(\beta,\omega)\delta_{k,k'}+\beta^{r_{0}}\beta'^{-r_{0}}\mathcal{G}^{(0)}_{\mp}(\beta,\omega)T_{\mp}(\omega)G^{(0)}_{\mp}(\beta',\omega)\right].
\end{align}

\subsubsection{\textbf{Free LDOS}}
The first term of $\mathcal{G}_{\mp}(x,x',\omega)$ is (see Appendix \ref{app-IV} for details)
\begin{align}
    \mathcal{G}_{\mp}(x,x',\omega)_{1}&\equiv\int_{-\pi}^{\pi}\frac{\mathrm{d} k}{2\pi}\frac{\mathrm{d} k'}{2\pi}\beta^{x}\beta'^{-x'}\mathcal{G}^{(0)}_{\mp}(k,\omega)\delta_{k,k'}=\frac{1}{L}\int_{-\pi}^{\pi}\frac{\mathrm{d} k}{2\pi}\beta^{x-x'}\mathcal{G}^{(0)}_{\mp}(k,\omega)=\frac{1}{L}\oint_{C_{1}}\frac{\mathrm{d} \beta}{2\pi i\beta}\beta^{x-x'}\mathcal{G}^{(0)}_{\mp}(k,\omega).
\end{align}
Supposing $r<1$ , i.e., the pole $r\beta_{F}^{-1}$ lies in $C_{1}$, we summarize the above conclusions in the table \ref{tab1}, and
\begin{align}
   \mathcal{G}^{(0)}_{\mp}(\beta,\omega)=\frac{1}{\omega-H(\beta)\pm i\delta}= \frac{-\beta}{(t+\gamma)(\beta-\beta_{F})(\beta-r\beta_{F}^{-1})}. 
\end{align}
(i) If $\mathrm{Im}\left[\omega\right]>0,k_{F}>0$, denote $\beta_{F}=e^{i|k_{F}|}$, only $r\beta_{F}^{-1}=re^{-i|k_{F}|}$ lies in $C_{1}$ for $\omega+i\delta$ ($\mathcal{G}^{(0)}_{-}$), while $\beta_{F}$ and $r\beta_{F}^{-1}$ both lie in $C_{1}$ for $\omega-i\delta$ ($\mathcal{G}^{(0)}_{+}$). We obtain (see Appendix \ref{app-IV} for details)
\begin{align}
    \label{sumg0}
    \sum_{k} \mathcal{G}^{(0)}_{-}(k,\omega)&=\frac{L}{2i\sqrt{(t+\gamma)(t-\gamma)}\sin{(|k_{F}|+i\log{\sqrt{r}})}},
\\
    \sum_{k} \mathcal{G}^{(0)}_{+}(k,\omega)&=0,
\end{align}
and thus,
\begin{align}
    T^{pos}_{-}(\omega)&=\frac{2i\tau U\sin{\kappa_{F}^{+}}}{2i\tau\sin{\kappa_{F}^{+}}-LU},\\
    T^{pos}_{+}(\omega)&=\frac{U}{1-U\sum_{k}\mathcal{G}^{(0)}_{+}(k,\omega)}=U,
    \end{align}
where we have set $\tau=\sqrt{(t+\gamma)(t-\gamma)}, \kappa_{F}^{+}=|k_{F}|+i\log{\sqrt{r}}$, and the superscript ``$pos$" denotes $k_{F}>0$. When $\gamma=0$, $T^{pos}_{-}(\omega)$ returns to Hermitian counterpart $T_{-}(\omega)$, while $T^{pos}_{+}(\omega)$ does not.
The free Green's functions in real space are (see Appendix \ref{app-IV} for details)
\begin{align}
    \mathcal{G}^{(0)}_{-}(x,x,\omega)&=\frac{1}{2 iL\sqrt{(t+\gamma)(t-\gamma)}\sin{(k_{F}+i\log{\sqrt{r}})}},
\\
    \mathcal{G}^{(0)}_{+}(x,x,\omega)&=0.
\end{align}
The corresponding free LDOSs are (see Appendix \ref{app-IV} for details)
\begin{align}
    \varrho^{(0)}_{-}(x,\omega)&=-\frac{1}{\pi}\mathrm{Im}\left[\mathcal{G}^{(0)}_{-}(x,x,\omega)\right]=\frac{1}{2\pi L \sqrt{(t+\gamma)(t-\gamma)}}\frac{\sin{k_{F}}\cosh{(\log{\sqrt{r}})}}{\left(\sin{k_{F}}\cosh{(\log{\sqrt{r}})}\right)^{2}+\left(\cos{k_{F}}\sinh{(\log{\sqrt{r}})}\right)^{2}},\\
    \varrho^{(0)}_{+}(x,\omega)&=\frac{1}{\pi}\mathrm{Im}\left[\mathcal{G}^{(0)}_{+}(x,x,\omega)\right]=0.
    \end{align}
Similarly, when $\gamma=0$, $\varrho^{(0)}_{-}(x,\omega)$ returns to Hermitian counterpart, while $\varrho^{(0)}_{+}(x,\omega)$ does not.\\
(ii) If $\mathrm{Im}\left[\omega\right]<0,k_{F}<0$, denote $\beta_{F}=e^{-i|k_{F}|}$, $\beta_{F}$ and $r\beta_{F}^{-1}=re^{i|k_{F}|}$ both lie in $C_{1}$ for $\omega+i\delta$ ($\mathcal{G}^{(0)}_{-}$), while only  $r\beta_{F}^{-1}$ lies in $C_{1}$ for $\omega-i\delta$ ($\mathcal{G}^{(0)}_{+}$). We obtain (see Appendix \ref{app-IV} for details)
\begin{align}
    \sum_{k} \mathcal{G}^{(0)}_{-}(k,\omega) &=0,
\\
    \sum_{k} \mathcal{G}^{(0)}_{+}(k,\omega)&=-\frac{L}{2i\sqrt{(t+\gamma)(t-\gamma)}\sin{(|k_{F}|-i\log{\sqrt{r}})}},
\end{align}
and thus,
\begin{align}
    T^{neg}_{-}(\omega)&=\frac{U}{1-U\sum_{k}\mathcal{G}^{(0)}_{+}(k,\omega)}=U,\\
    T^{neg}_{+}(\omega)&=\frac{2i\tau U\sin{\kappa_{F}^{-}}}{2i\tau\sin{\kappa_{F}^{-}}+LU}.
    \end{align}
where we have set $\kappa_{F}^{-}=|k_{F}|-i\log{\sqrt{r}}$, and the superscript ``$neg$" denotes $k_{F}<0$. When $\gamma=0$, $T^{neg}_{+}(\omega)$ returns to Hermitian counterpart $T_{-}(\omega)$, while $T^{neg}_{-}(\omega)$ does not. The free Green's functions in real space are (see Appendix \ref{app-IV} for details)
\begin{align}
    \mathcal{G}^{(0)}_{-}(x,x,\omega)&=0,
\\
    \mathcal{G}^{(0)}_{+}(x,x,\omega)
    &=-\frac{1}{2iL\sqrt{(t+\gamma)(t-\gamma)}\sin{(|k_{F}|-i\log{\sqrt{r}})}}.
\end{align}
The corresponding free LDOSs are (see Appendix \ref{app-IV} for details)
\begin{align}
    \varrho^{(0)}_{-}(x,\omega)&=-\frac{1}{\pi}\mathrm{Im}\left[\mathcal{G}^{(0)}_{-}(x,x,\omega)\right]=0,\\
    \varrho^{(0)}_{+}(x,\omega)&=\frac{1}{\pi}\mathrm{Im}\left[\mathcal{G}^{(0)}_{+}(x,x,\omega)\right]=\frac{1}{2\pi L \sqrt{(t+\gamma)(t-\gamma)}}\frac{\sin{k_{F}}\cosh{(\log{\sqrt{r}})}}{\left(\sin{k_{F}}\cosh{(\log{\sqrt{r}})}\right)^{2}+\left(\cos{k_{F}}\sinh{(\log{\sqrt{r}})}\right)^{2}}.
    \end{align}
Similarly, when $\gamma=0$, $\varrho^{(0)}_{+}(x,\omega)$ returns to Hermitian counterpart, while $\varrho^{(0)}_{-}(x,\omega)$ does not. We summarize the above conclusions in the table \ref{tab2}.

\begin{table}
    \renewcommand{\arraystretch}{2}
    \centering
    \scalebox{1.1}[1.1]{\begin{tabular}{c|c|c|c}
        \hline
        \hline
        Hamiltonian & Green's functions & $k_{F}>0$  & $k_{F}<0$   \\
         \hline
         \multirow{2}{*}{Hermitian}  & $\omega+i\delta$ ($retarded$) & $T_{-}(\omega)=\frac{2itU\sin{|k_{F}|}}{2it\sin{|k_{F}|}- LU}$ &  $T_{-}(\omega)=\frac{2itU\sin{|k_{F}|}}{2it\sin{|k_{F}|}- LU}$ \\
         \cline{2-4}
         & $\omega-i\delta$ ($advanced$)  & $T_{+}(\omega)=\frac{2itU\sin{|k_{F}|}}{2it\sin{|k_{F}|}+ LU}$ &    $T_{+}(\omega)=\frac{2itU\sin{|k_{F}|}}{2it\sin{|k_{F}|}+ LU}$                                 \\
         \hline
         \multirow{2}{*}{non-Hermitian} & $\omega+i\delta$ ($retarded$) & $T_{-}^{pos}(\omega)=\frac{2i\tau U\sin{\left(|k_{F}|+i\log{\sqrt{r}}\right)}}{2i\tau\sin{\left(|k_{F}|+i\log{\sqrt{r}}\right)}-LU}$ & $T^{neg}_{-}(\omega)=U$ \\
         \cline{2-4}
         & $\omega-i\delta$ ($advanced$)& $T_{+}^{pos}(\omega)=U$ & $T_{+}^{neg}(\omega)=\frac{2i\tau U\sin{\left(|k_{F}|-i\log{\sqrt{r}}\right)}}{2i\tau\sin{\left(|k_{F}|-i\log{\sqrt{r}}\right)}+LU}$ \\
         \hline
         \hline
    \end{tabular}}
    \caption{Summary of $T_{\pm}(\omega)$ in different cases.}
    \label{tab2}
\end{table}

\subsubsection{\textbf{Full LDOS}}

The second term of $\mathcal{G}_{\mp}(x,x',\omega)$ is (see Appendix \ref{app-IV} for details)
\begin{align}
    \mathcal{G}_{\mp}(x,x',\omega)_{2}=&\lim_{T,T'\rightarrow +\infty}\frac{T_{\mp}(\omega)}{(t+\gamma)^{2}}\oint_{C_{1}}\frac{\mathrm{d} \beta}{2\pi i}\frac{\beta^{x+r_{0}}}{(\beta-\beta_{F})(\beta-r\beta_{F}^{-1})}\left[e^{\pm i(\omega- H(\beta)\pm i\delta)T}-1\right]\nonumber\\
    &\times\oint_{C_{1}}\frac{\mathrm{d} \beta'}{2\pi i}\frac{\beta'^{-x'-r_{0}}}{(\beta'-\beta_{F})(\beta'-r\beta_{F}^{-1})}\left[e^{\pm i(\omega- H(\beta')\pm i\delta)T'}-1\right].
\end{align}
Assume $x=x'$ and $x+r_{0}>0$, the possible poles of $\mathcal{F}_{1}(\beta)\equiv\frac{\beta^{x+r_{0}}}{(\beta-\beta_{F})(\beta-r\beta_{F}^{-1})}$ and $\mathcal{F}_{2}(\beta')\equiv\frac{\beta'^{-x-r_{0}}}{(\beta'-\beta_{F})(\beta'-r\beta_{F}^{-1})}$ inside $C_{1}$ are $\beta_{F}, r\beta_{F}^{-1},0$, and
the corresponding residues are (see Appendix \ref{app-IV} for details)
\begin{align}
    \mathrm{Res}[\mathcal{F}_{1}(\beta_{F})]&=\lim_{\beta\rightarrow \beta_{F}}{\left[(\beta-\beta_{F})\mathcal{F}_{1}(\beta)\right]}=\frac{\beta_{F}^{x+r_{0}}}{\beta_{F}-r\beta_{F}^{-1}}=\frac{e^{ik_{F}(x+r_{0})}}{2i\sqrt{r}\sin{(k_{F}+i\log{\sqrt{r}})}},\\
    \mathrm{Res}[\mathcal{F}_{2}(\beta_{F})]&=\lim_{\beta\rightarrow \beta_{F}}{\left[(\beta-\beta_{F})\mathcal{F}_{2}(\beta)\right]}=\frac{\beta_{F}^{-(x+r_{0})}}{\beta_{F}-r\beta_{F}^{-1}}=\frac{e^{-ik_{F}(x+r_{0})}}{2i\sqrt{r}\sin{(k_{F}+i\log{\sqrt{r}})}},\\
    \mathrm{Res}[\mathcal{F}_{1}(r\beta_{F}^{-1})]&=\lim_{\beta\rightarrow r\beta_{F}^{-1}}{\left[(\beta-r\beta_{F}^{-1})\mathcal{F}_{1}(\beta)\right]}=\frac{\left(r\beta_{F}^{-1}\right)^{x+r_{0}}}{r\beta_{F}^{-1}-\beta_{F}}=\frac{r^{x+x_{0}}e^{- ik_{F}(x+r_{0})}}{-2i\sqrt{r}\sin{(k_{F}+i\log{\sqrt{r}})}},\\
    \mathrm{Res}[\mathcal{F}_{2}(r\beta_{F}^{-1})]&=\lim_{\beta\rightarrow r\beta_{F}^{-1}}{\left[(\beta-r\beta_{F}^{-1})\mathcal{F}_{2}(\beta)\right]}=\frac{\left(r\beta_{F}^{-1}\right)^{-(x+r_{0})}}{r\beta_{F}^{-1}-\beta_{F}}=\frac{r^{-(x+x_{0})}e^{ ik_{F}(x+r_{0})}}{-2i\sqrt{r}\sin{(k_{F}+i\log{\sqrt{r}})}},
\end{align}
\begin{align}
    \mathrm{Res}[\mathcal{F}_{2}(0)]=e^{-\log{\sqrt{r}}}\frac{e^{-ik_{F}m}-e^{i(k_{F}+i\log{r})m}}{-2i\sin{(k_{F}+i\log{\sqrt{r}})}}=r^{-\frac{x+r_{0}+1}{2}}\frac{\sin{\left[(k_{F}+i\log{\sqrt{r}})(x+r_{0})\right]}}{\sin{(k_{F}+i\log{\sqrt{r}})}},
\end{align}
If $\mathrm{Im}\left[\omega\right]>0,k_{F}>0$, we need to choose the retarded Green's function (see Appendix \ref{app-IV} for details),
\begin{align}
    \mathcal{G}_{-}(x,x,\omega)_{2}=-\frac{T_{-}^{pos}(\omega)}{4r(t+\gamma)^{2}\sin^{2}{(k_{F}+i\log{\sqrt{r}})}}\left[1-2ie^{-i(k_{F}+i\log{\sqrt{r}})(x+r_{0})}\sin{\left[(k_{F}+i\log{\sqrt{r}})(x+r_{0})\right]}\right],
\end{align}
where $T_{-}^{pos}(\omega)=\frac{2i\tau U\sin{\left(|k_{F}|+i\log{\sqrt{r}}\right)}}{2i\tau\sin{\left(|k_{F}|+i\log{\sqrt{r}}\right)}-LU}$.
The contribution of $\mathcal{G}_{-}(x,x,\omega)_{2}$ to LDOS is (see Appendix \ref{app-IV} for details)
\begin{align}
    -\frac{1}{\pi}\mathrm{Im}\left[\mathcal{G}_{-}(x,x,\omega)_{2}\right]=\frac{1}{\pi}e^{2(\log \sqrt{r})(x+r_{0})}\left\{\mathrm{Im}\left[\mathcal{R}_{-}^{pos}\right]\cos{\left[2|k_{F}|(x+r_{0})\right]}-\mathrm{Re}\left[\mathcal{R}_{-}^{pos}\right]\sin{\left[2|k_{F}|(x+r_{0})\right]}\right\},
\end{align}
where
\begin{align}
    \mathcal{R}_{-}^{pos}=\frac{T_{-}^{pos}(\omega)}{4r(t+\gamma)^{2}\sin^{2}{(k_{F}+i\log{\sqrt{r}})}}.
\end{align}
If $\mathrm{Im}\left[\omega\right]<0,k_{F}<0$, we need to choose the advanced Green's function (see Appendix \ref{app-IV} for details),
\begin{align}
    \mathcal{G}_{+}(x,x,\omega)_{2}=-\frac{T_{+}^{neg}(\omega)}{4r(t+\gamma)^{2}\sin^{2}{(k_{F}+i\log{\sqrt{r}})}}\left[1-2ie^{-i(k_{F}+i\log{\sqrt{r}})(x+r_{0})}\sin{\left[(k_{F}+i\log{\sqrt{r}})(x+r_{0})\right]}\right],
\end{align}
where $T_{+}^{neg}(\omega)=\frac{2i\tau U\sin{\left(|k_{F}|-i\log{\sqrt{r}}\right)}}{2i\tau\sin{\left(|k_{F}|-i\log{\sqrt{r}}\right)}+LU}$.
The contribution of $\mathcal{G}_{+}(x,x,\omega)_{2}$ to LDOS is (see Appendix \ref{app-IV} for details)
\begin{align}
    \frac{1}{\pi}\mathrm{Im}\left[\mathcal{G}_{+}(x,x,\omega)_{2}\right]=-\frac{1}{\pi}e^{2(\log \sqrt{r})(x+r_{0})}\left\{\mathrm{Im}\left[\mathcal{R}_{+}^{neg}\right]\cos{\left[2|k_{F}|(x+r_{0})\right]}+\mathrm{Re}\left[\mathcal{R}_{+}^{neg}\right]\sin{\left[2|k_{F}|(x+r_{0})\right]}\right\},
\end{align}
where
\begin{align}
    \mathcal{R}_{+}^{neg}=\frac{T_{+}^{neg}(\omega)}{4r(t+\gamma)^{2}\sin^{2}{(k_{F}+i\log{\sqrt{r}})}}.
\end{align}

In conclusion, the full LDOS of HN model with delta impurity is
\begin{align}
    \label{eqldoshnfull}
            \varrho_{-}(x,\omega)=&\varrho^{(0)}_{-}(x,\omega)+\frac{1}{\pi}e^{2(\log \sqrt{r})(x+r_{0})}\left\{\mathrm{Im}\left[\mathcal{R}_{-}^{pos}\right]\cos{\left[2|k_{F}|(x+r_{0})\right]}-\mathrm{Re}\left[\mathcal{R}_{-}^{pos}\right]\sin{\left[2|k_{F}|(x+r_{0})\right]}\right\}, & \mathrm{Im}\left[\omega\right]>0, \nonumber\\
            \varrho_{+}(x,\omega)=&\varrho^{(0)}_{+}(x,\omega)-\frac{1}{\pi}e^{2(\log \sqrt{r})(x+r_{0})}\left\{\mathrm{Im}\left[\mathcal{R}_{+}^{neg}\right]\cos{\left[2|k_{F}|(x+r_{0})\right]}+\mathrm{Re}\left[\mathcal{R}_{+}^{neg}\right]\sin{\left[2|k_{F}|(x+r_{0})\right]}\right\}, & \mathrm{Im}\left[\omega\right]<0,
    \end{align}
where, for $\gamma=\omega_{i}=0$, each $\varrho_{\pm}$ reduces to its Hermitian counterpart in Eq. (\ref{hermitianldos}).

\begin{figure}
    \centering
    \includegraphics[width = 1\textwidth]{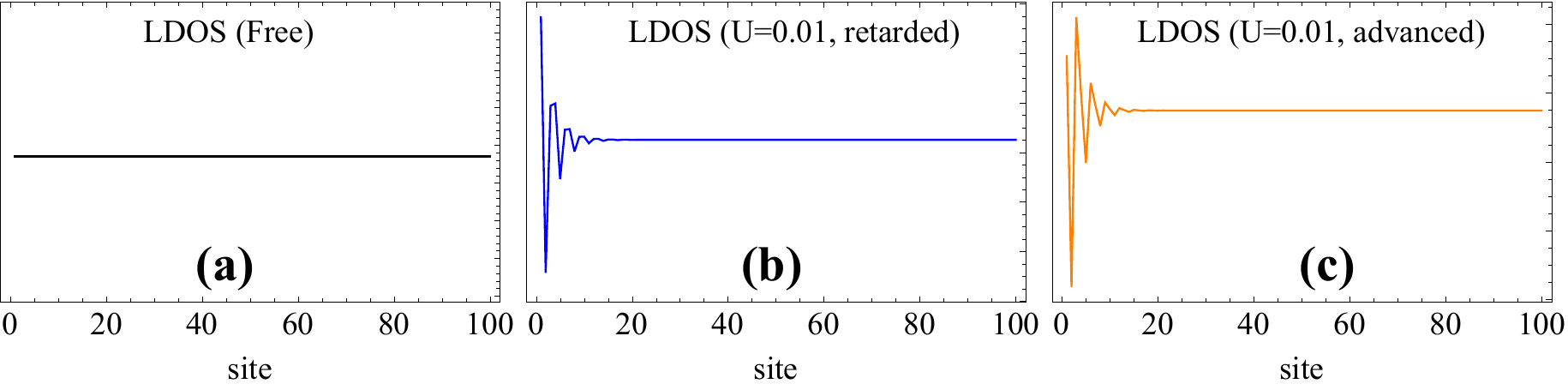}
    \caption{(a) Selected impurity-free LDOS $\varrho_{\mp}^{0}(x,\omega)$, $k_{F}=\pi/3$, showing a spatially uniform profile due to biorthogonal normalization. (b),(c) Selected LDOS with $U=0.01$ $\varrho_{\mp}(x,\omega)$, corresponding to $k_{F}=\pm \pi/3$, respectively.}
    \label{fig-density-NHher}
\end{figure}

Mathematically, biorthogonality is the natural generalization of the eigenstates from the Hermitian to the non-Hermitian case; conversely, in the Hermitian limit, the biorthogonal formalism naturally reduces to the orthonormal one. However, expectation values in the biorthogonal formulation obscure the properties of individual non-Hermitian right eigenstates. The impurity-free LDOS exhibits a spatially uniform profile [Fig. \ref{fig-density-NHher}(a)], which results from biorthogonal normalization; this uniform distribution has a different origin from that of the free single-particle right eigenstates under PBC. Consequently, the LDOS in Eq. (\ref{eqldoshnfull}) does not characterize the eigenstate obtained by impurity modification of a free single-particle state. Figs. \ref{fig-density-NHher}(b) and \ref{fig-density-NHher}(c) respectively show the selected LDOS $\varrho_{\mp}(x,\omega)$ (retarded and advanced) corresponding to $k_{F}=\pm \pi/3$; their spatial distributions are markedly different from those of the single-particle eigenstates. Physically, when an effective non-Hermitian Hamiltonian describes the state evolution of an open system, the measurement protocol must be formulated in either a biorthogonal or a self-normalized manner. The present work is devoted to analyzing Green's functions and the LDOS within the biorthogonal framework. Self-normalization can be equally important in specific settings, such as dynamical quantum phase transitions in nonequilibrium quenches \cite{zhou2018dynamical,jing2024biorthogonal,zhang2025self,fu2025ana,fu2026z2skin,pei2026quench}. Since biorthogonality provides the natural mathematical generalization, measurements without additional conditioning or postselection are expected in most cases to be based on the biorthogonal formulation, which highlights its central role.

\section{Conclusions}
We have developed a biorthogonal formulation of Green's functions for non-Hermitian systems and clarified how analytic continuation must be modified for complex spectra. Using the HN model, we showed that the conventional global $i\delta$ prescription is no longer applicable and proposed a consistent analytic-continuation scheme. We further generalized the formulation to systems with internal degrees of freedom, to the Matsubara formalism, and to systems with broken translational symmetry, where off-diagonal momentum-space Green's functions contribute to the real-space LDOS. Based on a free Hamiltonian plus a quadratic impurity term, we established a perturbative framework and applied it to the HN model with a single-site impurity. The biorthogonal generalization to non-Hermitian systems invalidates the Hermitian interpretation of the LDOS as a measure of the spatial distribution of single-particle eigenstates. Although restricted to quadratic systems, this work provides a systematic starting point for non-Hermitian impurity problems. The extension to general interacting many-body systems and concrete applications of our generalized Green's functions and LDOS to Friedel oscillations \cite{friedel2021} are left for future work.

\section*{Acknowledges}
Y.F. acknowledges support from  the National Natural Science Foundation of China under Grant No. 12604667, the Zhejiang Provincial Natural Science Foundation of China under Grant No. LQN27A040008 and the startup grant from Zhejiang Normal University under Grant No. YS304125915.

\appendix
\section{Case with internal degrees of freedom}
\label{app-Internal}
When internal degrees of freedom are present, the momentum label should be understood as $p\rightarrow (p,\alpha)$, where $\alpha=1,2,\ldots,\mathcal{D}$ denotes the band or internal eigenstate index. The single-particle Hamiltonian matrix $H(p)$ satisfies $H(p)\ket{u_{p,\alpha}}=\varepsilon_{p\alpha}\ket{u_{p\alpha}}$, where $\ket{u_{p\alpha}}=(u_{p,\alpha}^{1},\ldots,u_{p,\alpha}^{\mathcal{D}})^{T}$ is the eigenvector in the internal space. The second-quantized Hamiltonian is given by $\hat{H}=\sum_{p}c^{\dagger}_{p}H(p)\hat{c}_{p}$ with $\hat{c}_{p}=(\hat{c}_{p}^{1},\ldots,\hat{c}_{p}^{\mathcal{D}})^{T}$. The corresponding single-particle eigenstates are denoted as $\ket{\psi_{p\alpha}}=\ket{p}\otimes \ket{u_{p\alpha}}$, satisfying $\hat{H}\ket{\psi_{p\alpha}}=\varepsilon_{p\alpha}\ket{\psi_{p\alpha}}$. The free fermionic retarded Green's function with respect to the vacuum ground state, for example, should be expressed as 
\begin{align}
    \label{eqinterdeg}
    \left[G_{ret}^{(0)}(p,\omega)\right]_{\mu\nu}=\sum_{\alpha}\frac{u_{p\alpha}^{\mu}u^{\nu*}_{p\alpha}}{\omega-\varepsilon_{p\alpha}+i\delta}=\left[\frac{1}{\omega-H(p)+i\delta}\right]_{\mu\nu},
\end{align}
which is the form commonly used in the literature.
Further, when internal degrees of freedom are included in non-Hermitian Hamiltonians, Eq. (\ref{eqinterdeg}) admits a natural generalization to a biorthogonal representation involving left and right eigenstates,
\begin{align}
    \left[\mathcal{G}_{ret}^{(0)}(p,\omega)\right]_{\mu\nu}=\sum_{\alpha}\frac{u_{p\alpha}^{R,\mu}u^{L,\nu*}_{p\alpha}}{\omega-\varepsilon_{p\alpha}+i\delta}=\left[\frac{1}{\omega-H(p)+i\delta}\right]_{\mu\nu},
\end{align}
where $u_{p\alpha}^{R,\mu}$ and $u^{L,\nu}_{p\alpha}$ are right and left eigenstates of non-Hermitian $H(p)$, respectively.

\section{Derivation of the perturbation series}
\label{app-derper}
Differentiating the Matsubara Green's function in Eq. (\ref{eqmat-generic}) with respect to $\tau$, we obtain
\begin{align}
    \frac{\mathrm{d}}{\mathrm{d}\tau}\mathscr{G}(k,k',\tau)&=-\frac{\mathrm{d}}{\mathrm{d}\tau}\left[\Theta(\tau)\braket{c_{k}(\tau)c_{k'}^{\dagger}(0)}-\Theta(-\tau)\braket{c_{k'}^{\dagger}(0)c_{k}(\tau)}\right]\nonumber\\
    &=-\delta(\tau)\braket{\left(c_{k}(\tau)c_{k'}^{\dagger}(0)+c_{k'}^{\dagger}(0)c_{k}(\tau)\right)}-\left[\Theta(\tau)\braket{\frac{\mathrm{d}}{\mathrm{d}\tau}c_{k}(\tau)c_{k'}^{\dagger}(0)}-\Theta(-\tau)\braket{c_{k'}^{\dagger}(0)\frac{\mathrm{d}}{\mathrm{d}\tau}c_{k}(\tau)}\right]\nonumber\\
    &=-\delta(\tau)\delta_{kk'}-\left[\Theta(\tau)\braket{[H,c_{k}(\tau)]c_{k'}^{\dagger}(0)}-\Theta(-\tau)\braket{c_{k'}^{\dagger}(0)[H,c_{k}(\tau)]}\right]\nonumber\\
    &=-\delta(\tau)\delta_{kk'}-\varepsilon_{k}\mathscr{G}(k,k',\tau)-\sum_{k''}U(k-k'') \mathscr{G}(k'',k',\tau),
\end{align}
where we have used the Heisenberg equation $\frac{\mathrm{d}c_{k}(\tau)}{\mathrm{d}\tau}=[H,c_{k}(\tau)]=-\varepsilon_{k}c_{k}(\tau)-\sum_{k''}U(k-k'')c_{k''}(\tau)$. We thus arrive at
\begin{align}
    \label{eqdiffmas}
    (-\frac{\mathrm{d}}{\mathrm{d}\tau}-\varepsilon_{k})\mathscr{G}(k,k',\tau)=\delta(\tau)\delta_{kk'}+\sum_{k''}U(k-k'') \mathscr{G}(k'',k',\tau).
\end{align}
Using the Fourier transform relations
\begin{align}
    &\mathscr{G}(k,k',\tau)=\frac{1}{\beta}\sum_{\omega_{n}}e^{-i\omega_{n}\tau}\mathscr{G}(k,k',i\omega_{n}),\\
    &\mathscr{G}(k.k',i\omega_{n})=\int_{0}^{\beta}\mathrm{d}\tau e^{i\omega_{n}\tau}\mathscr{G}(k,k',\tau),\\
    &\frac{1}{\beta}\int_{0}^{\beta}\mathrm{d}\tau e^{i(\omega_{n}-\omega_{m})\tau}=\delta_{nm},\\
    &\int_{0}^{\beta}\mathrm{d}\tau e^{i\omega_{m}\delta(\tau-0^{+})}=1,
\end{align}
Eq. (\ref{eqdiffmas}) becomes
\begin{align}
    (i\omega_{n}-\varepsilon_{k})\mathscr{G}(k,k',i\omega_{n})=\delta_{kk'}+\sum_{k''}U(k-k'') \mathscr{G}(k'',k',i\omega_{n}),
\end{align}
that is,
\begin{align}
    \mathscr{G}(k,k',i\omega_{n})=\mathscr{G}^{(0)}(k,i\omega_{n})\delta_{kk'}+\mathscr{G}^{(0)}(k,i\omega_{n})\sum_{k''}U(k-k'') \mathscr{G}(k'',k',i\omega_{n}).
\end{align}

\section{Derivation details for Sec.~III}
\label{app-III}
The details between the DOS $g(\omega)$ and LDOS $\varrho(x,\omega)$ are
\begin{align}
    \label{eqgeneldos}
    \varrho(x,\omega)&=-\frac{1}{\pi}\mathrm{Im}\left[\mathcal{G}_{ret}(x,x,\omega)\right]\nonumber\\
    &=-\frac{1}{\pi}\mathrm{Im}\left[\int\frac{\mathrm{d}k}{2\pi}\frac{\mathrm{d}k'}{2\pi}e^{i(k-k')x}\mathcal{G}_{ret}(k,k',\omega)\right]\nonumber\\
    &=-\frac{1}{\pi}\mathrm{Im}\left[\int\frac{\mathrm{d}k}{2\pi}\frac{\mathrm{d}\Delta k}{2\pi}e^{i\Delta kx}\mathcal{G}_{ret}(k+\Delta k,k,\omega)\right],
\end{align}
\begin{align}
    g(\omega)&=\sum_{x}\varrho(x,\omega)\nonumber\\
    &=-\frac{1}{\pi}\mathrm{Im}\left[\sum_{x}\int\frac{\mathrm{d}k}{2\pi}\frac{\mathrm{d}\Delta k}{2\pi}e^{i\Delta kx}\mathcal{G}_{ret}(k+\Delta k,k,\omega)\right]\nonumber\\
    &=-\frac{1}{\pi}\mathrm{Im}\left[\int\frac{\mathrm{d}k}{2\pi}\frac{\mathrm{d}\Delta k}{2\pi}(L\delta_{\Delta k,0})\mathcal{G}_{ret}(k+\Delta k,k,\omega)\right]\nonumber\\
    &=-2\frac{1}{2\pi}\mathrm{Im}\left[\int\frac{\mathrm{d}k}{2\pi}\mathcal{G}_{ret}(k,k,\omega)\right]\nonumber\\
    &=\frac{1}{2\pi}\int \frac{dk}{2\pi}A(k,\omega).
\end{align}
Here, $\int \mathrm{d}x e^{i\Delta kx}=\frac{1}{L}\sum_{x}e^{i\Delta kx}=\delta_{\Delta k,0}$, $\int\frac{\mathrm{d}k}{2\pi}\delta_{k,k'}=\frac{1}{L}$, and the density of $x$ and $k$ (the number in unit volume) is $\frac{1}{L}$ and $\frac{L}{2\pi}$ in $x$- and $k$-space, respectively.

Generalizing to the non-Hermitian single-band band, the DOS can be given by
\begin{align}
    g(\omega)&=\frac{1}{N}\sum_{k}\delta(\omega_{r}-\mathrm{Re}\left[E(k)\right])\delta(\omega_{i}-\mathrm{Re}\left[E(k)\right])\nonumber\\
    &=\frac{1}{N}\sum_{k}\delta(\left|\omega-E(k)\right|)\nonumber\\
    &=\int\frac{\mathrm{d}^{d}k}{(2\pi)^{d}}\delta(\left|\omega-E(k)\right|)\nonumber\\
    &=\int\frac{\mathrm{d}k_{\perp}\mathrm{d}S_{\omega}}{(2\pi)^{d}}\delta(\left|\omega-E(k)\right|)\nonumber\\
    &=\int\frac{\mathrm{d}\omega\mathrm{d}S_{\omega}}{(2\pi)^{d}\left(\nabla_{k}\omega\right)}\delta(\left|\omega-E(k)\right|),
\end{align}
especially for 1D systems
\begin{align}
    g^{(0)}(\omega)&=\frac{1}{N}\sum_{k}\delta(\omega_{r}-\mathrm{Re}\left[E(k)\right])\delta(\omega_{i}-\mathrm{Re}\left[E(k)\right])\nonumber\\
    &=\frac{1}{N}\sum_{k}\delta(\left|\omega-E(k)\right|)\nonumber\\
    &=\int\frac{\mathrm{d}k}{2\pi}\delta(\left|\omega-E(k)\right|).
\end{align}

In the continuous coordinate space, we obtain
\begin{align}
    \int\mathrm{d}r\varsigma^{(0)}(r,\omega)&=\int\mathrm{d}r\int\frac{\mathrm{d}k}{2\pi}\delta(\left|\omega-E(k)\right|)\frac{1}{\sqrt{L}}\sum_{x} e^{ikx}W^{*}(x-r)\frac{1}{\sqrt{L}}\sum_{x'} e^{-ikx'}W(x'-r)\nonumber\\
    &=\frac{1}{L}\int\mathrm{d}r\frac{\mathrm{d}k}{2\pi}\sum_{x,x'}\delta(\left|\omega-E(k)\right|)e^{ik(x-x')}W^{*}(x-r)W(x'-r)\nonumber\\
    &=\frac{1}{L}\int\frac{\mathrm{d}k}{2\pi}\sum_{x,x'}\delta(\left|\omega-E(k)\right|)e^{ik(x-x')}\delta_{xx'}\nonumber\\
    &=\frac{1}{L}\int\frac{\mathrm{d}k}{2\pi}\frac{L\mathrm{d}k'}{2\pi}\sum_{x,x'}\delta(\left|\omega-E(k)\right|)e^{ikx-ik'x'}\delta_{xx'}\delta_{kk'}\nonumber\\
    &=\sum_{x}\int\frac{\mathrm{d}k}{2\pi}\frac{\mathrm{d}k'}{2\pi}\delta(\left|\omega-E(k)\right|)e^{i(k-k')x}\delta_{kk'}\nonumber\\
    &=\sum_{x} \varrho^{(0)}(x,\omega)\nonumber\\
    &=g^{(0)}(\omega).
\end{align}

\section{Derivation details for Sec.~IV}
\label{app-IV}
\subsection{Hermitian limit}
Apply the form of the perturbation series in Eq. (\ref{eqpersers}) to the delta-impurity case, we can derive the full retarded or advanced Green's function via analytical continuation
\begin{align}
    \label{pertaser}
    G(k,k',\omega)&=\sum_{n=0}^{+\infty}G^{(n)}(k,k',\omega)\nonumber\\
                  =&G^{(0)}(k,\omega)\delta_{k,k'}+\sum_{n=1}^{+\infty}\sum_{k_{1},k_{2},\ldots,k_{n-1}}G^{(0)}(k,\omega)U(k-k_{1})G^{(0)}(k_{1},\omega)U(k_{1}-k_{2})G^{(0)}(k_{2},\omega)\ldots \nonumber\\
                  & \ldots G^{(0)}(k_{n-1},\omega)U(k_{n-2}-k_{n-1})G^{(0)}(k_{n-1},\omega)U(k_{n-1}-k')G^{(0)}(k',\omega)\nonumber\\
                  =&G^{(0)}(k,\omega)\delta_{k,k'}+\sum_{n=1}^{+\infty}\sum_{k_{1},k_{2},\ldots,k_{n-1}}G^{(0)}(k,\omega)Ue^{i(k-k_{1})r_{0}}G^{(0)}(k_{1},\omega)Ue^{i(k_{1}-k_{2})r_{0}}G^{(0)}(k_{2},\omega)\ldots \nonumber\\
                  & \ldots G^{(0)}(k_{n-1},\omega)Ue^{i(k_{n-2}-k_{n-1})r_{0}}G^{(0)}(k_{n-1},\omega)Ue^{i(k_{n-1}-k')r_{0}}G^{(0)}(k',\omega)\nonumber\\
                  =&G^{(0)}(k,\omega)\delta_{k,k'}+e^{i(k-k')r_{0}}\sum_{n=1}^{+\infty}\sum_{k_{1},k_{2},\ldots,k_{n-1}}G^{(0)}(k,\omega)UG^{(0)}(k_{1},\omega)UG^{(0)}(k_{2},\omega)\ldots \nonumber\\
                  & \ldots G^{(0)}(k_{n-1},\omega)UG^{(0)}(k_{n-1},\omega)UG^{(0)}(k',\omega)\nonumber\\
                  =&G^{(0)}(k,\omega)\delta_{k,k'}+e^{i(k-k')r_{0}}G^{(0)}(k,\omega)T(\omega)G^{(0)}(k',\omega),
\end{align}
where
\begin{align}
    \label{tmatrix}
    T(\omega)&=\left(\sum_{n=1}^{+\infty}\sum_{k_{1},k_{2},\ldots,k_{n-1}}UG^{(0)}(k_{1},\omega)UG^{(0)}(k_{2},\omega)\ldots  G^{(0)}(k_{n-1},\omega)UG^{(0)}(k_{n-1},\omega)\right)U\nonumber\\
    &=\sum_{n=0}^{+\infty}\left(\sum_{k}UG^{(0)}(k,\omega)\right)^{n}U\nonumber\\
    &=\frac{U}{1-U\sum_{k}G^{(0)}(k,\omega)},
\end{align}
and $U$ must be small enough such that $|U\sum_{k}G^{(0)}(k,\omega)|<1$ ensuring the geometric series valid, i.e., the impurity is a perturbation.

The free Green's function ($U=0$) is ($\frac{1}{L}\sum_{k}\delta_{k,k'}=\frac{1}{L}\Longrightarrow \int\frac{\mathrm{d}k}{2\pi}\delta_{k,k'}=\frac{1}{L}$)
\begin{align}
    G_{\mp}^{(0)}(x,x',\omega)&=\int_{-\pi}^{\pi}\frac{\mathrm{d} k}{2\pi}\frac{\mathrm{d} k'}{2\pi}e^{ikx-ik'x'}G^{(0)}_{\mp}(k,\omega)\delta_{k,k'}\nonumber\\
    &=\frac{1}{L}\int_{-\pi}^{\pi}\frac{\mathrm{d} k}{2\pi}e^{ik(x-x')}\left(-\frac{1}{\omega- h(k)\pm i\delta}\lim_{T\rightarrow +\infty}\left[e^{\pm i(\omega- h(k)\pm i\delta)T}-1\right]\right)\nonumber\\
    &=-\lim_{T\rightarrow +\infty}\frac{1}{L}\oint_{C_{1}}\frac{\mathrm{d} \beta}{2\pi i\beta}\beta^{x-x'}\frac{1}{\omega-t\beta-t\beta^{-1}\pm i\delta}\left[e^{\pm i(\omega- h(\beta)\pm i\delta)T}-1\right]\nonumber\\
    &=\lim_{T\rightarrow +\infty}\frac{1}{L}\oint_{C_{1}}\frac{\mathrm{d} \beta}{2\pi i\beta}\beta^{x-x'}\frac{\beta}{t(\beta^{2}-\frac{\omega\pm i\delta}{t}\beta+1)}\left[e^{\pm i(\omega- h(\beta)\pm i\delta)T}-1\right]\nonumber\\
    &=\lim_{T\rightarrow +\infty}\frac{1}{L}\oint_{C_{1}}\frac{\mathrm{d} \beta}{2\pi i}\beta^{x-x'}\frac{1}{t(\beta^{2}-\frac{\omega\pm i\delta}{t}\beta+1)}\left[e^{\pm i(\omega- h(\beta)\pm i\delta)T}-1\right].
\end{align}

Denote the first term of $G_{\mp}(x,x',\omega)$ as $G_{\mp}(x,x',\omega)_{1}=G^{(0)}_{\mp}(x,x',\omega)$, the second term with impurity contribution is derived as 
\begin{align}
    G_{\mp}(x,x',\omega)_{2}&=\int_{-\pi}^{\pi}\frac{\mathrm{d} k}{2\pi}\frac{\mathrm{d} k'}{2\pi}e^{ik(x+r_{0})}e^{ik'(-x'-r_{0})}G^{(0)}_{\mp}(\beta,\omega)T_{\mp}(\omega)G^{(0)}_{\mp}(\beta',\omega)\nonumber\\
    &=\oint_{C_{1}}\frac{\mathrm{d} \beta}{2\pi i\beta}\frac{\mathrm{d} \beta'}{2\pi i\beta'}\beta^{x+r_{0}}\beta'^{-x'-r_{0}} \left(-\frac{1}{\omega- h(\beta)\pm i\delta}\lim_{T\rightarrow +\infty}\left[e^{\pm i(\omega- h(\beta)\pm i\delta)T}-1\right]\right)T_{\mp}(\omega)\nonumber\\
    &\quad\times\left(-\frac{1}{\omega- h(\beta')\pm i\delta}\lim_{T'\rightarrow +\infty}\left[e^{\pm i(\omega- h(\beta')\pm i\delta)T'}-1\right]\right)\nonumber\\
    &=\oint_{C_{1}}\frac{\mathrm{d} \beta}{2\pi i\beta}\frac{\mathrm{d} \beta'}{2\pi i\beta'}\beta^{x+r_{0}}\beta'^{-x'-r_{0}} \left(\frac{\beta}{t(\beta-\beta_{F}^{+})(\beta-\beta_{F}^{-})}\lim_{T\rightarrow +\infty}\left[e^{\pm i(\omega- h(\beta)\pm i\delta)T}-1\right]\right)T_{\mp}(\omega)\nonumber\\
    &\quad\times\left(\frac{\beta'}{t(\beta'-\beta_{F}^{+})(\beta'-\beta_{F}^{-})}\lim_{T'\rightarrow +\infty}\left[e^{\pm i(\omega- h(\beta')\pm i\delta)T'}-1\right]\right)\nonumber\\
    &=\lim_{T,T'\rightarrow +\infty}\frac{T_{\mp}(\omega)}{t^{2}}\oint_{C_{1}}\frac{\mathrm{d} \beta}{2\pi i}\frac{\beta^{x+r_{0}}}{(\beta-\beta_{F}^{+})(\beta-\beta_{F}^{-})}\left[e^{\pm i(\omega- h(\beta)\pm i\delta)T}-1\right]\nonumber\\
    &\quad\times\oint_{C_{1}}\frac{\mathrm{d} \beta'}{2\pi i}\frac{\beta'^{-x'-r_{0}}}{(\beta'-\beta_{F}^{+})(\beta'-\beta_{F}^{-})}\left[e^{\pm i(\omega- h(\beta')\pm i\delta)T'}-1\right].
\end{align}
We need to calculate that
\begin{align}
    \sum_{k}G^{(0)}_{\mp}(k,\omega)&=L\int_{-\pi}^{\pi}\frac{dk}{2\pi}\left(-\frac{1}{\omega- h(k)\pm i\delta}\lim_{T\rightarrow +\infty}\left[e^{\pm i(\omega- h(k)\pm i\delta)T}-1\right]\right)\nonumber\\
    &=L\oint_{C_{1}}\frac{\mathrm{d}\beta}{2\pi i \beta}\frac{\beta}{t(\beta-\beta_{F}^{+})(\beta-\beta_{F}^{-})}\lim_{T\rightarrow +\infty}\left[e^{\pm i(\omega- h(k)\pm i\delta)T}-1\right]\nonumber\\
    &=\lim_{T\rightarrow +\infty}\frac{L}{t}\oint_{C_{1}}\frac{\mathrm{d}\beta}{2\pi i }\frac{1}{(\beta-\beta_{F}^{+})(\beta-\beta_{F}^{-})}\left[e^{\pm i(\omega- h(k)\pm i\delta)T}-1\right]\nonumber\\
    &=\mp \frac{L}{t(\beta_{F}^{-}-\beta_{F}^{+})}\nonumber\\
    &=\pm\frac{L}{2it\sin{k_{F}}},
\end{align}
which leads to 
\begin{align}
   \label{tmatrixexp}
   T_{\mp}(\omega)&=\frac{U}{1-U\sum_{k}G^{(0)}_{\mp}(k,\omega)}=\frac{U}{1\mp U\frac{L}{2it\sin{k_{F}}}}=\frac{2itU\sin{k_{F}}}{2it\sin{k_{F}}\mp LU}\nonumber\\
   &=\frac{2itU\sin{k_{F}}(-2it\sin{k_{F}}\mp UL)}{4t^{2}\sin^{2}{k_{F}}+U^{2}L^{2}}=\frac{4t^{2}U\sin^{2}{k_{F}}\mp 2itU^{2}L\sin{k_{F}}}{4t^{2}\sin^{2}{k_{F}}+U^{2}L^{2}}.
\end{align}

We apply mathematical induction method to calculated $\mathrm{Res}[F_{2}(0)]$:
\begin{align}
    m=1: \qquad\frac{\mathrm{d}}{\mathrm{d}\beta}\frac{1}{(\beta-\beta_{F}^{+})(\beta-\beta_{F}^{-})}&=(-1)\left[(\beta-\beta_{F}^{+})^{-2}(\beta-\beta_{F}^{-})^{-1}+(\beta-\beta_{F}^{+})^{-1}(\beta-\beta_{F}^{-})^{-2}\right]\nonumber\\
    &=(-1)\sum_{i=0}^{1}(\beta-\beta_{F}^{+})^{-1+i-1}(\beta-\beta_{F}^{-})^{-i-1};\nonumber\\
    m=2: \qquad\frac{\mathrm{d}^{2}}{\mathrm{d}\beta^{2}}\frac{1}{(\beta-\beta_{F}^{+})(\beta-\beta_{F}^{-})}&=(-1)(-2)\left[(\beta-\beta_{F}^{+})^{-3}(\beta-\beta_{F}^{-})^{-1}+(\beta-\beta_{F}^{+})^{-2}(\beta-\beta_{F}^{-})^{-2}+(\beta-\beta_{F}^{+})^{-1}(\beta-\beta_{F}^{-})^{-3}\right]\nonumber\\
    &=(-1)(-2)\sum_{i=0}^{2}(\beta-\beta_{F}^{+})^{-2+i-1}(\beta-\beta_{F}^{-})^{-i-1};\nonumber\\
    \text{if}: \qquad \frac{\mathrm{d}^{m}}{\mathrm{d}\beta^{m}}\frac{1}{(\beta-\beta_{F}^{+})(\beta-\beta_{F}^{-})}&=\prod_{j=1}^{m}(-j)\sum_{i=0}^{m}(\beta-\beta_{F}^{+})^{-m+i-1}(\beta-\beta_{F}^{-})^{-i-1};\nonumber
\end{align}
then
\begin{align}
    &\frac{\mathrm{d}^{m+1}}{\mathrm{d}\beta^{m+1}}\frac{1}{(\beta-\beta_{F}^{+})(\beta-\beta_{F}^{-})}\nonumber\\
    &=\prod_{j=1}^{m}(-j)\sum_{i=0}^{m}\left[(-m+i-1)(\beta-\beta_{F}^{+})^{-(m+1)+i-1}(\beta-\beta_{F}^{-})^{-i-1}+(-i-1)(\beta-\beta_{F}^{+})^{-m+i-1}(\beta-\beta_{F}^{-})^{-i-1-1}\right]\nonumber\\
    &=\prod_{j=1}^{m+1}(-j)\sum_{i=0}^{m+1}(\beta-\beta_{F}^{+})^{-(m+1)+i-1}(\beta-\beta_{F}^{-})^{-i-1}\nonumber\\
    &=(-1)^{m+1}(m+1)!\sum_{i=0}^{m+1}(\beta-\beta_{F}^{+})^{-(m+1)+i-1}(\beta-\beta_{F}^{-})^{-i-1}.
\end{align}
Therefore
\begin{align}
    \mathrm{Res}[F_{2}(0)]&=\lim_{\beta\rightarrow 0}{\left[\frac{1}{(m-1)!}\frac{\mathrm{d}^{m-1}}{\mathrm{d}\beta^{m-1}}\frac{1}{(\beta-\beta_{F}^{+})(\beta-\beta_{F}^{-})}\right]}=(-1)^{m-1}\sum_{j=0}^{m-1}(-\beta_{F}^{+})^{-(m-1)+j-1}(-\beta_{F}^{-})^{-j-1}\nonumber\\
    &=\sum_{j=0}^{m-1}(\beta_{F}^{+})^{-(m-1)+j-1}(\beta_{F}^{-})^{-j-1}=\sum_{j=0}^{m-1}e^{ik_{F}(-(m-1)+j-1)}e^{-ik_{F}(-j-1)}=\frac{\sin{(k_{F}m)}}{\sin{k_{F}}}=\frac{\sin{\left[k_{F}(x+r_{0})\right]}}{\sin{k_{F}}}
\end{align}
Thus, 
\begin{align}
    G_{\mp}(x,x,\omega)_{2}&=\lim_{T,T'\rightarrow +\infty}\frac{T_{\mp}(\omega)}{t^{2}}\oint_{C_{1}}\frac{\mathrm{d} \beta}{2\pi i}\frac{\beta^{x+r_{0}}}{(\beta-\beta_{F}^{+})(\beta-\beta_{F}^{-})}\left[e^{\pm i(\omega- h(\beta)\pm i\delta)T}-1\right]\nonumber\\
    &\quad\times\oint_{C_{1}}\frac{\mathrm{d} \beta'}{2\pi i}\frac{\beta'^{-x-r_{0}}}{(\beta'-\beta_{F}^{+})(\beta'-\beta_{F}^{-})}\left[e^{\pm i(\omega- h(\beta')\pm i\delta)T'}-1\right]\nonumber\\
    &=\lim_{T,T'\rightarrow +\infty}\frac{\frac{4t^{2}U\sin^{2}{k_{F}}\mp 2itU^{2}L\sin{k_{F}}}{4t^{2}\sin^{2}{k_{F}}+U^{2}L^{2}}}{t^{2}}\frac{e^{\mp ik_{F}(x+r_{0})}}{\mp 2i\sin{k_{F}}}\left[e^{\pm i(\omega- h(\beta_{F}^{\mp})\pm i\delta)T}-1\right]\nonumber\\
    &\quad\times\left[\frac{e^{\pm ik_{F}(x+r_{0})}}{\mp 2i\sin{k_{F}}}+\frac{\sin{\left[k_{F}(x+r_{0})\right]}}{\sin{k_{F}}}\right]\left[e^{\pm i(\omega- h(\beta_{F}^{\mp})\pm i\delta)T'}-1\right]\nonumber\\
    &=\frac{\frac{4t^{2}U\sin^{2}{k_{F}}\mp 2itU^{2}L\sin{k_{F}}}{4t^{2}\sin^{2}{k_{F}}+U^{2}L^{2}}}{t^{2}}\frac{e^{\mp ik_{F}(x+r_{0})}}{\mp 2i\sin{k_{F}}}\left[\frac{e^{\pm ik_{F}(x+r_{0})}}{\mp 2i\sin{k_{F}}}+\frac{\sin{\left[k_{F}(x+r_{0})\right]}}{\sin{k_{F}}}\right]\nonumber\\
    &=\frac{U^{2}L\sin{\left[2k_{F}(x+r_{0})\right]}/2t\sin{k_{F}}-U\cos{\left[2k_{F}(x+r_{0})\right]}\pm iU^{2}L\cos{\left[2k_{F}(x+r_{0})\right]}/2t\sin{k_{F}}\pm iU\sin{\left[2k_{F}(x+r_{0})\right]}}{4t^{2}\sin^{2}{k_{F}}+U^{2}L^{2}}
\end{align}

\subsection{Non-Hermitian case}
\subsubsection{{Free LDOS}}
(i) If $\mathrm{Im}\left[\omega\right]>0,k_{F}>0$, we calculate
\begin{align}
    \label{sumg0}
    \sum_{k} \mathcal{G}^{(0)}_{-}(k,\omega)&=-L\int_{-\pi}^{\pi}\frac{dk}{2\pi}\frac{1}{\omega-2t\cos{k}-2i\gamma\sin{k}+i\delta}\lim_{T\rightarrow +\infty}\left[e^{i(\omega- H(k)+ i\delta)T}-1\right]\nonumber\\
    &=-\lim_{T\rightarrow +\infty}L\oint_{C_{1}}\frac{\mathrm{d}\beta}{2\pi i \beta}\frac{-\beta}{(t+\gamma)(\beta-\beta_{F})(\beta-r\beta_{F}^{-1})}\left[e^{i(\omega- H(\beta)+ i\delta)T}-1\right]\nonumber\\
    &=\lim_{T\rightarrow +\infty}\frac{L}{(t+\gamma)}\oint_{C_{1}}\frac{\mathrm{d}\beta}{2\pi i }\frac{1}{(\beta-\beta_{F})(\beta-r\beta_{F}^{-1})}\left[e^{i(\omega- H(\beta)+ i\delta)T}-1\right]\nonumber\\
    &=\lim_{T\rightarrow +\infty}\frac{L}{(t+\gamma)(r\beta_{F}^{-1}-\beta_{F})}\left[e^{i(\omega- H(r\beta_{F}^{-1})+ i\delta)T}-1\right]\nonumber\\
    &=-\frac{L}{(t+\gamma)\sqrt{r}\left[e^{-i(|k_{F}|+i\log{\sqrt{r}})}-e^{i(|k_{F}|+i\log{\sqrt{r}})}\right]}\nonumber\\
    &=\frac{L}{2i\sqrt{(t+\gamma)(t-\gamma)}\sin{(|k_{F}|+i\log{\sqrt{r}})}},
\end{align}
\begin{align}
    \sum_{k} \mathcal{G}^{(0)}_{+}(k,\omega)&=-L\int_{-\pi}^{\pi}\frac{dk}{2\pi}\frac{1}{\omega-2t\cos{k}-2i\gamma\sin{k}-i\delta}\lim_{T\rightarrow +\infty}\left[e^{-i(\omega- H(k)- i\delta)T}-1\right]\nonumber\\
    &=-\lim_{T\rightarrow +\infty}L\oint_{C_{1}}\frac{\mathrm{d}\beta}{2\pi i \beta}\frac{-\beta}{(t+\gamma)(\beta-\beta_{F})(\beta-r\beta_{F}^{-1})}\left[e^{-i(\omega- H(\beta)- i\delta)T}-1\right]\nonumber\\
    &=\lim_{T\rightarrow +\infty}\frac{L}{(t+\gamma)}\oint_{C_{1}}\frac{\mathrm{d}\beta}{2\pi i }\frac{1}{(\beta-\beta_{F})(\beta-r\beta_{F}^{-1})}\left[e^{-i(\omega- H(\beta)- i\delta)T}-1\right]\nonumber\\
    &=-\frac{L}{(t+\gamma)}\left[\frac{1}{(r\beta_{F}^{-1}-\beta_{F})}+\frac{1}{(\beta_{F}-r\beta_{F}^{-1})}\right]\nonumber\\
    &=0,
\end{align}
and thus,
\begin{align}
    T^{pos}_{-}(\omega)&=\frac{U}{1-U\sum_{k}\mathcal{G}^{(0)}_{-}(k,\omega)}
    =\frac{U}{1-\frac{LU}{2i\sqrt{(t+\gamma)(t-\gamma)}\sin{(|k_{F}|+i\log{\sqrt{r}})}}}
    =\frac{U}{1-\frac{LU}{2i\tau\sin{\kappa_{F}^{+}}}}
    =\frac{2i\tau U\sin{\kappa_{F}^{+}}}{2i\tau\sin{\kappa_{F}^{+}}-LU},\\
    T^{pos}_{+}(\omega)&=\frac{U}{1-U\sum_{k}\mathcal{G}^{(0)}_{+}(k,\omega)}=U,
    \end{align}
where we have set $\tau=\sqrt{(t+\gamma)(t-\gamma)}, \kappa_{F}^{+}=|k_{F}|+i\log{\sqrt{r}}$, and the superscript $pos$ denotes $k_{F}>0$.
The free Green's functions in real space read as
\begin{align}
    \mathcal{G}^{(0)}_{-}(x,x,\omega)&=\int_{-\pi}^{\pi}\frac{\mathrm{d} k}{2\pi}\frac{\mathrm{d} k'}{2\pi}\beta^{x}\beta'^{-x'}\mathcal{G}^{(0)}_{-}(k,\omega)\delta_{k,k'}&\nonumber\\
    &=\frac{1}{L}\int_{-\pi}^{\pi}\frac{\mathrm{d} k}{2\pi}\mathcal{G}^{(0)}_{-}(k,\omega)\nonumber\\
    &=-\frac{1}{L}\int_{-\pi}^{\pi}\frac{dk}{2\pi}\frac{1}{\omega-2t\cos{k}-2i\gamma\sin{k}+i\delta}\lim_{T\rightarrow +\infty}\left[e^{i(\omega- H(k)+ i\delta)T}-1\right]\nonumber\\
    &=\frac{1}{2 iL\sqrt{(t+\gamma)(t-\gamma)}\sin{(k_{F}+i\log{\sqrt{r}})}},
\end{align}
\begin{align}
    \mathcal{G}^{(0)}_{+}(x,x,\omega)&=\int_{-\pi}^{\pi}\frac{\mathrm{d} k}{2\pi}\frac{\mathrm{d} k'}{2\pi}\beta^{x}\beta'^{-x'}\mathcal{G}^{(0)}_{+}(k,\omega)\delta_{k,k'}&\nonumber\\
    &=\frac{1}{L}\int_{-\pi}^{\pi}\frac{\mathrm{d} k}{2\pi}\mathcal{G}^{(0)}_{+}(k,\omega)\nonumber\\
    &=-\frac{1}{L}\int_{-\pi}^{\pi}\frac{dk}{2\pi}\frac{1}{\omega-2t\cos{k}-2i\gamma\sin{k}-i\delta}\lim_{T\rightarrow +\infty}\left[e^{-i(\omega- H(k)- i\delta)T}-1\right]\nonumber\\
    &=0.
\end{align}
The corresponding free LDOSs are
\begin{align}
    \varrho^{(0)}_{-}(x,\omega)&=-\frac{1}{\pi}\mathrm{Im}\left[\mathcal{G}^{(0)}_{-}(x,x,\omega)\right]\nonumber\\
    &=-\frac{1}{\pi}\mathrm{Im}\left[\frac{1}{2 iL\sqrt{(t+\gamma)(t-\gamma)}\left(\sin{k_{F}}\cos{(i\log{\sqrt{r}})}+\cos{k_{F}}\sin{(i\log{\sqrt{r}})}\right)}\right]\nonumber\\
    &=\frac{1}{2\pi L \sqrt{(t+\gamma)(t-\gamma)}}\frac{\sin{k_{F}}\cosh{(\log{\sqrt{r}})}}{\left(\sin{k_{F}}\cosh{(\log{\sqrt{r}})}\right)^{2}+\left(\cos{k_{F}}\sinh{(\log{\sqrt{r}})}\right)^{2}},\\
    \varrho^{(0)}_{+}(x,\omega)&=\frac{1}{\pi}\mathrm{Im}\left[\mathcal{G}^{(0)}_{+}(x,x,\omega)\right]=0.
    \end{align}

(ii) If $\mathrm{Im}\left[\omega\right]<0,k_{F}<0$, we calculate
\begin{align}
    \sum_{k} \mathcal{G}^{(0)}_{-}(k,\omega)&=-L\int_{-\pi}^{\pi}\frac{dk}{2\pi}\frac{1}{\omega-2t\cos{k}-2i\gamma\sin{k}+i\delta}\lim_{T\rightarrow +\infty}\left[e^{i(\omega- H(k)+ i\delta)T}-1\right]\nonumber\\
    &=-\lim_{T\rightarrow +\infty}L\oint_{C_{1}}\frac{\mathrm{d}\beta}{2\pi i \beta}\frac{-\beta}{(t+\gamma)(\beta-\beta_{F})(\beta-r\beta_{F}^{-1})}\left[e^{i(\omega- H(\beta)+ i\delta)T}-1\right]\nonumber\\
    &=\lim_{T\rightarrow +\infty}\frac{L}{(t+\gamma)}\oint_{C_{1}}\frac{\mathrm{d}\beta}{2\pi i }\frac{1}{(\beta-\beta_{F})(\beta-r\beta_{F}^{-1})}\left[e^{i(\omega- H(\beta)+ i\delta)T}-1\right]\nonumber\\
    &=\lim_{T\rightarrow +\infty}\frac{L}{(t+\gamma)}\left[\frac{e^{i(\omega- H(r\beta_{F}^{-1})+ i\delta)T}-1}{(r\beta_{F}^{-1}-\beta_{F})}+\frac{e^{i(\omega- H(\beta_{F})+ i\delta)T}-1}{(\beta_{F}-r\beta_{F}^{-1})}\right]\nonumber\\
    &=-\frac{L}{(t+\gamma)}\left[\frac{1}{(r\beta_{F}^{-1}-\beta_{F})}+\frac{1}{(\beta_{F}-r\beta_{F}^{-1})}\right]\nonumber\\
    &=0,
\end{align}
\begin{align}
    \sum_{k} \mathcal{G}^{(0)}_{+}(k,\omega)&=-L\int_{-\pi}^{\pi}\frac{dk}{2\pi}\frac{1}{\omega-2t\cos{k}-2i\gamma\sin{k}-i\delta}\lim_{T\rightarrow +\infty}\left[e^{-i(\omega- H(k)- i\delta)T}-1\right]\nonumber\\
    &=-\lim_{T\rightarrow +\infty}L\oint_{C_{1}}\frac{\mathrm{d}\beta}{2\pi i \beta}\frac{-\beta}{(t+\gamma)(\beta-\beta_{F})(\beta-r\beta_{F}^{-1})}\left[e^{-i(\omega- H(\beta)- i\delta)T}-1\right]\nonumber\\
    &=\lim_{T\rightarrow +\infty}\frac{L}{(t+\gamma)}\oint_{C_{1}}\frac{\mathrm{d}\beta}{2\pi i }\frac{1}{(\beta-\beta_{F})(\beta-r\beta_{F}^{-1})}\left[e^{-i(\omega- H(\beta)- i\delta)T}-1\right]\nonumber\\
    &=-\frac{L}{(t+\gamma)\sqrt{r}\left[e^{i(|k_{F}|-i\log{\sqrt{r}})}-e^{-i(|k_{F}|-i\log{\sqrt{r}})}\right]}\nonumber\\
    &=-\frac{L}{2i\sqrt{(t+\gamma)(t-\gamma)}\sin{(|k_{F}|-i\log{\sqrt{r}})}},
\end{align}
and thus,
\begin{align}
    T^{neg}_{-}(\omega)&=\frac{U}{1-U\sum_{k}\mathcal{G}^{(0)}_{-}(k,\omega)}=U,\\
    T^{neg}_{+}(\omega)&=\frac{U}{1-U\sum_{k}\mathcal{G}^{(0)}_{+}(k,\omega)}
    =\frac{U}{1+\frac{LU}{2i\sqrt{(t+\gamma)(t-\gamma)}\sin{(|k_{F}|-i\log{\sqrt{r}})}}}
    =\frac{U}{1+\frac{LU}{2i\tau\sin{\kappa_{F}^{-}}}}
    =\frac{2i\tau U\sin{\kappa_{F}^{-}}}{2i\tau\sin{\kappa_{F}^{-}}+LU}.
    \end{align}
where we have set $\kappa_{F}^{-}=|k_{F}|-i\log{\sqrt{r}}$, and the superscript $neg$ denotes $k_{F}<0$. The free Green's functions in real space read as
\begin{align}
    \mathcal{G}^{(0)}_{-}(x,x,\omega)&=\int_{-\pi}^{\pi}\frac{\mathrm{d} k}{2\pi}\frac{\mathrm{d} k'}{2\pi}\beta^{x}\beta'^{-x'}\mathcal{G}^{(0)}_{-}(k,\omega)\delta_{k,k'}&\nonumber\\
    &=\frac{1}{L}\int_{-\pi}^{\pi}\frac{\mathrm{d} k}{2\pi}\mathcal{G}^{(0)}_{-}(k,\omega)\nonumber\\
    &=-\frac{1}{L}\int_{-\pi}^{\pi}\frac{dk}{2\pi}\frac{1}{\omega-2t\cos{k}-2i\gamma\sin{k}+i\delta}\lim_{T\rightarrow +\infty}\left[e^{i(\omega- H(k)+ i\delta)T}-1\right]\nonumber\\
    &=0,
\end{align}
\begin{align}
    \mathcal{G}^{(0)}_{+}(x,x,\omega)&=\int_{-\pi}^{\pi}\frac{\mathrm{d} k}{2\pi}\frac{\mathrm{d} k'}{2\pi}\beta^{x}\beta'^{-x'}\mathcal{G}^{(0)}_{+}(k,\omega)\delta_{k,k'}&\nonumber\\
    &=\frac{1}{L}\int_{-\pi}^{\pi}\frac{\mathrm{d} k}{2\pi}\mathcal{G}^{(0)}_{+}(k,\omega)\nonumber\\
    &=-\frac{1}{L}\int_{-\pi}^{\pi}\frac{dk}{2\pi}\frac{1}{\omega-2t\cos{k}-2i\gamma\sin{k}-i\delta}\lim_{T\rightarrow +\infty}\left[e^{-i(\omega- H(k)- i\delta)T}-1\right]\nonumber\\
    &=-\frac{1}{2iL\sqrt{(t+\gamma)(t-\gamma)}\sin{(|k_{F}|-i\log{\sqrt{r}})}}.
\end{align}
The corresponding free LDOSs are
\begin{align}
    \varrho^{(0)}_{-}(x,\omega)&=-\frac{1}{\pi}\mathrm{Im}\left[\mathcal{G}^{(0)}_{-}(x,x,\omega)\right]=0,\\
    \varrho^{(0)}_{+}(x,\omega)&=\frac{1}{\pi}\mathrm{Im}\left[\mathcal{G}^{(0)}_{+}(x,x,\omega)\right]\nonumber\\
    &=-\frac{1}{\pi}\mathrm{Im}\left[\frac{1}{2 iL\sqrt{(t+\gamma)(t-\gamma)}\left(\sin{k_{F}}\cos{(i\log{\sqrt{r}})}-\cos{k_{F}}\sin{(i\log{\sqrt{r}})}\right)}\right]\nonumber\\
    &=\frac{1}{2\pi L \sqrt{(t+\gamma)(t-\gamma)}}\frac{\sin{k_{F}}\cosh{(\log{\sqrt{r}})}}{\left(\sin{k_{F}}\cosh{(\log{\sqrt{r}})}\right)^{2}+\left(\cos{k_{F}}\sinh{(\log{\sqrt{r}})}\right)^{2}}.
    \end{align}

\subsubsection{\textbf{Full LDOS}}

The second term of $\mathcal{G}_{\mp}(x,x',\omega)$ is derived as
\begin{align}
    &\mathcal{G}_{\mp}(x,x',\omega)_{2}\equiv\int_{-\pi}^{\pi}\frac{\mathrm{d} k}{2\pi}\frac{\mathrm{d} k'}{2\pi}\beta^{x+r_{0}}\beta'^{-x'-r_{0}}\mathcal{G}^{(0)}_{\mp}(\beta,\omega)T_{\mp}(\omega)\mathcal{G}_{\mp}^{(0)}(\beta',\omega)\nonumber\\
    =&\oint_{C_{1}}\frac{\mathrm{d} \beta}{2\pi i\beta}\frac{\mathrm{d} \beta'}{2\pi i\beta'}\beta^{x+r_{0}}\beta'^{-x'-r_{0}}\left(-\frac{1}{\omega- H(\beta)\pm i\delta}\lim_{T\rightarrow +\infty}\left[e^{\pm i(\omega- H(\beta)\pm i\delta)T}-1\right]\right)T_{\mp}(\omega)\nonumber\\
    &\times \left(-\frac{1}{\omega- H(\beta')\pm i\delta}\lim_{T\rightarrow +\infty}\left[e^{\pm i(\omega-H(\beta')\pm i\delta)T}-1\right]\right)\nonumber\\
    =&\oint_{C_{1}}\frac{\mathrm{d} \beta}{2\pi i\beta}\frac{\mathrm{d} \beta'}{2\pi i\beta'}\beta^{x+r_{0}}\beta'^{-x'-r_{0}}
    \left(\frac{\beta}{(t+\gamma)(\beta-\beta_{F})(\beta-r\beta_{F}^{-1})}\lim_{T\rightarrow +\infty}\left[e^{\pm i(\omega- H(\beta)\pm i\delta)T}-1\right]\right)T_{\mp}(\omega)\nonumber\\
    &\times\left(\frac{\beta'}{(t+\gamma)(\beta'-\beta_{F})(\beta'-r\beta_{F}^{-1})}\lim_{T'\rightarrow +\infty}\left[e^{\pm i(\omega- H(\beta')\pm i\delta)T'}-1\right]\right)\nonumber\\
    =&\lim_{T,T'\rightarrow +\infty}\frac{T_{\mp}(\omega)}{(t+\gamma)^{2}}\oint_{C_{1}}\frac{\mathrm{d} \beta}{2\pi i}\frac{\beta^{x+r_{0}}}{(\beta-\beta_{F})(\beta-r\beta_{F}^{-1})}\left[e^{\pm i(\omega- H(\beta)\pm i\delta)T}-1\right]\oint_{C_{1}}\frac{\mathrm{d} \beta'}{2\pi i}\frac{\beta'^{-x'-r_{0}}}{(\beta'-\beta_{F})(\beta'-r\beta_{F}^{-1})}\left[e^{\pm i(\omega- H(\beta')\pm i\delta)T'}-1\right].
\end{align}
$\mathrm{Res}[\mathcal{F}_{2}(0)]$ is derived as
\begin{align}
    \mathrm{Res}[\mathcal{F}_{2}(0)]&=\lim_{\beta\rightarrow 0}{\left[\frac{1}{(m-1)!}\frac{\mathrm{d}^{m-1}}{\mathrm{d}\beta^{m-1}}\frac{1}{(\beta-\beta_{F})(\beta-r\beta_{F}^{-1})}\right]}=(-1)^{m-1}\sum_{j=0}^{m-1}(-\beta_{F})^{-(m-1)+j-1}(-r\beta_{F}^{-1})^{-j-1}\nonumber\\
    &=\sum_{j=0}^{m-1}(\beta_{F})^{-(m-1)+j-1}(r\beta_{F}^{-1})^{-j-1}=\sum_{j=0}^{m-1}e^{ik_{F}(-(m-1)+j-1)}\left(re^{-ik_{F}}\right)^{(-j-1)}=r^{-\frac{x+r_{0}+1}{2}}\frac{\sin{\left[(k_{F}+i\log{\sqrt{r}})(x+r_{0})\right]}}{\sin{(k_{F}+i\log{\sqrt{r}})}},
\end{align}
\textcolor{blue}{If $\mathrm{Im}\left[\omega\right]>0,k_{F}>0$,}
\begin{align}
    \mathcal{G}_{-}(x,x,\omega)_{2}&=\lim_{T,T'\rightarrow +\infty}\frac{T_{-}^{pos}(\omega)}{(t+\gamma)^{2}}\oint_{C_{1}}\frac{\mathrm{d} \beta}{2\pi i}\frac{\beta^{x+r_{0}}}{(\beta-\beta_{F})(\beta-r\beta_{F}^{-1})}\left[e^{ i(\omega- H(\beta)+ i\delta)T}-1\right]\nonumber\\
    &\times\oint_{C_{1}}\frac{\mathrm{d} \beta'}{2\pi i}\frac{\beta'^{-x'-r_{0}}}{(\beta'-\beta_{F})(\beta'-r\beta_{F}^{-1})}\left[e^{ i(\omega- H(\beta')+ i\delta)T'}-1\right]\nonumber\\
    &=\lim_{T,T'\rightarrow +\infty}\frac{T_{-}^{pos}(\omega)}{(t+\gamma)^{2}}\frac{r^{(x+r_{0})}e^{- ik_{F}(x+r_{0})}}{-2i\sqrt{r}\sin{(k_{F}+i\log{\sqrt{r}})}}\left[e^{ i(\omega- H(r\beta_{F}^{-1})+ i\delta)T}-1\right]\nonumber\\
    &\times \left[\frac{r^{-(x+r_{0})}e^{ ik_{F}(x+r_{0})}}{-2i\sqrt{r}\sin{(k_{F}+i\log{\sqrt{r}})}}+r^{-\frac{x+r_{0}+1}{2}}\frac{\sin{\left[(k_{F}+i\log{\sqrt{r}})(x+r_{0})\right]}}{\sin{(k_{F}+i\log{\sqrt{r}})}}\right]\left[e^{ i(\omega- H(r\beta_{F}^{-1})+ i\delta)T'}-1\right]\nonumber\\
    &=\frac{T_{-}^{pos}(\omega)}{(t+\gamma)^{2}}\frac{r^{(x+r_{0})}e^{- ik_{F}(x+r_{0})}}{-2i\sqrt{r}\sin{(k_{F}+i\log{\sqrt{r}})}}\left[\frac{r^{-(x+r_{0})}e^{ ik_{F}(x+r_{0})}}{-2i\sqrt{r}\sin{(k_{F}+i\log{\sqrt{r}})}}+r^{-\frac{x+r_{0}+1}{2}}\frac{\sin{\left[(k_{F}+i\log{\sqrt{r}})(x+r_{0})\right]}}{\sin{(k_{F}+i\log{\sqrt{r}})}}\right]\nonumber\\
    &=-\frac{T_{-}^{pos}(\omega)}{4r(t+\gamma)^{2}\sin^{2}{(k_{F}+i\log{\sqrt{r}})}}\left[1-2ie^{-i(k_{F}+i\log{\sqrt{r}})(x+r_{0})}\sin{\left[(k_{F}+i\log{\sqrt{r}})(x+r_{0})\right]}\right],
\end{align}
where $T_{-}^{pos}(\omega)=\frac{2i\tau U\sin{\left(|k_{F}|+i\log{\sqrt{r}}\right)}}{2i\tau\sin{\left(|k_{F}|+i\log{\sqrt{r}}\right)}-LU}$.
The contribution of $\mathcal{G}_{-}(x,x,\omega)_{2}$ to LDOS is 
\begin{align}
    &-\frac{1}{\pi}\mathrm{Im}\left[\mathcal{G}_{-}(x,x,\omega)_{2}\right]=\frac{1}{\pi}\mathrm{Im}\left\{\frac{T_{-}^{pos}(\omega)}{4r(t+\gamma)^{2}\sin^{2}{(k_{F}+i\log{\sqrt{r}})}}\left[1-2ie^{-i(k_{F}+i\log{\sqrt{r}})(x+r_{0})}\sin{\left[(k_{F}+i\log{\sqrt{r}})(x+r_{0})\right]}\right]\right\}\nonumber\\
    &=\frac{1}{\pi}\mathrm{Im}\left\{\mathcal{R}_{-}^{pos}\left[1-2ie^{-i(k_{F}+i\log{\sqrt{r}})(x+r_{0})}\sin{\left[(k_{F}+i\log{\sqrt{r}})(x+r_{0})\right]}\right]\right\}\nonumber\\
    &=\frac{1}{\pi}e^{2(\log \sqrt{r})(x+r_{0})}\left\{\mathrm{Im}\left[\mathcal{R}_{-}^{pos}\right]\cos{\left[2|k_{F}|(x+r_{0})\right]}-\mathrm{Re}\left[\mathcal{R}_{-}^{pos}\right]\sin{\left[2|k_{F}|(x+r_{0})\right]}\right\},
\end{align}
where
\begin{align}
    \mathcal{R}_{-}^{pos}=\frac{T_{-}^{pos}(\omega)}{4r(t+\gamma)^{2}\sin^{2}{(k_{F}+i\log{\sqrt{r}})}}.
\end{align}
\textcolor{blue}{If $\mathrm{Im}\left[\omega\right]<0,k_{F}<0$, }
\begin{align}
    \mathcal{G}_{+}(x,x,\omega)_{2}&=\lim_{T,T'\rightarrow +\infty}\frac{T_{+}^{neg}(\omega)}{(t+\gamma)^{2}}\oint_{C_{1}}\frac{\mathrm{d} \beta}{2\pi i}\frac{\beta^{x+r_{0}}}{(\beta-\beta_{F})(\beta-r\beta_{F}^{-1})}\left[e^{ -i(\omega- H(\beta)- i\delta)T}-1\right]\nonumber\\
    &\times\oint_{C_{1}}\frac{\mathrm{d} \beta'}{2\pi i}\frac{\beta'^{-x'-r_{0}}}{(\beta'-\beta_{F})(\beta'-r\beta_{F}^{-1})}\left[e^{ -i(\omega- H(\beta')- i\delta)T'}-1\right]\nonumber\\
    &=\lim_{T,T'\rightarrow +\infty}\frac{T_{+}^{neg}(\omega)}{(t+\gamma)^{2}}\frac{r^{(x+r_{0})}e^{- ik_{F}(x+r_{0})}}{-2i\sqrt{r}\sin{(k_{F}+i\log{\sqrt{r}})}}\left[e^{- i(\omega- H(r\beta_{F}^{-1})- i\delta)T}-1\right]\nonumber\\
    &\times \left[\frac{r^{-(x+r_{0})}e^{ ik_{F}(x+r_{0})}}{-2i\sqrt{r}\sin{(k_{F}+i\log{\sqrt{r}})}}+r^{-\frac{x+r_{0}+1}{2}}\frac{\sin{\left[(k_{F}+i\log{\sqrt{r}})(x+r_{0})\right]}}{\sin{(k_{F}+i\log{\sqrt{r}})}}\right]\left[e^{ -i(\omega- H(r\beta_{F}^{-1})- i\delta)T'}-1\right]\nonumber\\
    &=\frac{T_{+}^{neg}(\omega)}{(t+\gamma)^{2}}\frac{r^{(x+r_{0})}e^{- ik_{F}(x+r_{0})}}{-2i\sqrt{r}\sin{(k_{F}+i\log{\sqrt{r}})}}\left[\frac{r^{-(x+r_{0})}e^{ ik_{F}(x+r_{0})}}{-2i\sqrt{r}\sin{(k_{F}+i\log{\sqrt{r}})}}+r^{-\frac{x+r_{0}+1}{2}}\frac{\sin{\left[(k_{F}+i\log{\sqrt{r}})(x+r_{0})\right]}}{\sin{(k_{F}+i\log{\sqrt{r}})}}\right]\nonumber\\
    &=-\frac{T_{+}^{neg}(\omega)}{4r(t+\gamma)^{2}\sin^{2}{(k_{F}+i\log{\sqrt{r}})}}\left[1-2ie^{-i(k_{F}+i\log{\sqrt{r}})(x+r_{0})}\sin{\left[(k_{F}+i\log{\sqrt{r}})(x+r_{0})\right]}\right],
\end{align}
where $T_{+}^{neg}(\omega)=\frac{2i\tau U\sin{\left(|k_{F}|-i\log{\sqrt{r}}\right)}}{2i\tau\sin{\left(|k_{F}|-i\log{\sqrt{r}}\right)}+LU}$.
The contribution of $\mathcal{G}_{+}(x,x,\omega)_{2}$ to LDOS is 
\begin{align}
    &\frac{1}{\pi}\mathrm{Im}\left[\mathcal{G}_{+}(x,x,\omega)_{2}\right]=-\frac{1}{\pi}\mathrm{Im}\left\{\frac{T_{+}^{neg}(\omega)}{4r(t+\gamma)^{2}\sin^{2}{(k_{F}+i\log{\sqrt{r}})}}\left[1-2ie^{-i(k_{F}+i\log{\sqrt{r}})(x+r_{0})}\sin{\left[(k_{F}+i\log{\sqrt{r}})(x+r_{0})\right]}\right]\right\}\nonumber\\
    &=-\frac{1}{\pi}\mathrm{Im}\left\{\mathcal{R}_{+}^{neg}\left[1-2ie^{-i(k_{F}+i\log{\sqrt{r}})(x+r_{0})}\sin{\left[(k_{F}+i\log{\sqrt{r}})(x+r_{0})\right]}\right]\right\}\nonumber\\
    &=-\frac{1}{\pi}e^{2(\log \sqrt{r})(x+r_{0})}\left\{\mathrm{Im}\left[\mathcal{R}_{+}^{neg}\right]\cos{\left[2|k_{F}|(x+r_{0})\right]}+\mathrm{Re}\left[\mathcal{R}_{+}^{neg}\right]\sin{\left[2|k_{F}|(x+r_{0})\right]}\right\},
\end{align}
where
\begin{align}
    \mathcal{R}_{+}^{neg}=\frac{T_{+}^{neg}(\omega)}{4r(t+\gamma)^{2}\sin^{2}{(k_{F}+i\log{\sqrt{r}})}}.
\end{align}

\bibliography{reference}
\end{document}